\documentclass[11pt,letterpaper]{article}

\usepackage[margin=1in]{geometry}
\usepackage[T1]{fontenc}
\usepackage[utf8]{inputenc}
\usepackage{lmodern}
\usepackage{microtype}

\usepackage{amsmath,amssymb,amsthm,mathtools}

\usepackage{booktabs,array,tabularx}
\usepackage{graphicx}
\usepackage{xcolor}
\usepackage{tikz}
\usetikzlibrary{arrows.meta,calc}
\usepackage{pgfplots}
\pgfplotsset{compat=1.18}
\usepackage{float}
\usepackage[font=small,labelfont=bf]{caption}
\usepackage{enumitem}

\usepackage[numbers,sort&compress]{natbib}
\usepackage[hidelinks]{hyperref}
\hypersetup{pdftitle={Auction Design for Mass Privatization: Pricing Firms and Allocating Ownership}, pdfauthor={Alexander Rom}}
\usepackage{url}

\theoremstyle{plain}
\newtheorem{proposition}{Proposition}
\newtheorem{corollary}{Corollary}

\theoremstyle{definition}

\newtheorem{assumption}{Assumption}

\theoremstyle{remark}

\newcommand{\Ins}[1]{\mathcal{I}_{#1}}
\newcommand{\BU}[1]{B^{U}_{#1}}
\newcommand{\VU}[1]{V^{U}_{#1}}
\newcommand{\pz}[1]{p^{0}_{#1}}
\newcommand{\qs}{q^{*}}
\newcommand{\tx}{\tau}
\newcommand{\cv}{\lambda}
\newcommand{\kh}{\hat k}
\newcommand{\wn}{\underline{w}}
\newcommand{\nmin}{\underline{n}}
\newcommand{\rout}{\bar r_{\mathrm{out}}}
\newcommand{\rins}{\bar r_{\mathrm{ins}}}
\newcommand{\words}[1]{\text{\small #1}}
\DeclareUrlCommand\code{\urlstyle{tt}}

\graphicspath{{figures/}}

\title{\textbf{Auction Design for Mass Privatization:\\
Pricing Firms and Allocating Ownership}}
\author{Alexander Rom\thanks{Email: \texttt{arom@usc.edu}.
The simulation code and every result reported here are available at
\url{https://github.com/Arom-MFE/mass-privatization-auctions}.}\\[2pt]
{\normalsize University of Southern California}}
\date{December 2026}

\begin{document}

\maketitle
\thispagestyle{empty}

\begin{abstract}
\noindent Mass privatization hands thousands of state firms to citizens who have almost no savings and no prices to go by. In Russia's voucher auctions citizens bid before any firm had a price, and each voucher bought more shares when fewer vouchers were submitted. We design a two-round auction mechanism that reverses this order and evaluate it both analytically and computationally. Investors first bid cash for a block of every firm in an ascending clock auction, so every firm has a price before any voucher is spent, and citizens receive most of the cash. Each firm's employees then bid vouchers for a block of their own firm in a proportional auction with a price floor, and a fund holds the rest for all citizens. We prove that truthful bidding is dominant for investors, that the floor caps what employees gain when colleagues stay away, and that every citizen who never bids ends with the same value per voucher. We also derive the exact trade-off between the employees' premium and what other citizens keep. In a simulated economy citizens outside the firms keep 77 percent of the value of their vouchers, against 32 percent under the rebuilt Russian system. When both systems give employees a block of equal size, those citizens still keep about a third more. 


\end{abstract}

\clearpage
\setcounter{page}{1}
\section{Introduction}\label{sec:intro}

The transition from a centrally planned economy to a market economy requires the state to pass thousands of firms to private owners within a few years, although its citizens have almost no savings and no market has ever put a price on a firm. An ordinary sale cannot solve this problem of allocation, and the rules that take its place decide who ends up owning the firms. In the early 1990s several countries turned to mass privatization and gave every citizen vouchers, claims that could be spent only on shares \cite{bsv1994}.

Vouchers gave citizens something to pay with, but they did not give the firms a price. In Russia's program, the largest, citizens bid for firms that no market had valued, and a voucher bought more shares the fewer vouchers came to an auction, so it paid to keep other bidders away \cite{bkt2000}.

How should a state pass its firms to private owners when its citizens have no money to buy them and no prices to go by? Economists who helped to design the Russian system treated mass privatization mainly as a matter of politics and of corporate governance \cite{bsv1994}. We treat the sale itself as a problem of market design, with rules stated exactly and judged against stated objectives. This paper proposes a two-round auction mechanism that separates the valuation of the firms from the allocation of their ownership. Investors, who hold cash and know how to value a firm, bid first, so every firm has a price before any voucher is spent, and each later step is tied to that price by rule. We call the managers and workers of a firm its insiders and a citizen who works in none of the firms an outsider, and we count vouchers in points.

In round 1 investors bid cash for a fixed block of every firm in an ascending clock auction. What the winner pays, scaled up to the whole firm, is the firm's cash price. Most of the cash, hard currency that investors bring into the economy, is paid to citizens, the same amount per point, and the rest is a tax. In round 2 the insiders of each firm bid points for a block of their own firm in a proportional auction with a floor. Shares go to bidders in proportion to their points, as in Russia, but the price cannot fall below a published floor however few bid. Outsiders never bid. They receive cash and keep a claim on every firm through a fund that holds the remaining shares.

We value what everyone ends with at cash prices and judge the design on seven objectives drawn from the Russian record. Part of what we find holds by rule. In round 1 it is a dominant strategy for an investor to bid up to their own value, so competing bids price every firm (Proposition~\ref{prop:dominant}). In round 2 the floor caps what insiders gain when colleagues stay away, at a factor of 1.45 for our block sizes (Proposition~\ref{prop:floor}). Every citizen who does not bid ends with the same value per point, and citizens as a group lose only the tax (Proposition~\ref{prop:settlement}). Round~2 has no dominant strategy, because an insider has to guess how many colleagues will bid. The size of the insiders' block is a political judgment the design cannot avoid, and whatever they gain above the average is paid by outsiders, on terms that an accounting identity, the frontier, states exactly (Proposition~\ref{prop:frontier}).

To measure how much each group ends with, we simulate the design and the Russian system, rebuilt from its rules, on the same artificial economy. Under the design every outsider keeps 77 percent of the value of their points, against 32 percent on average under the Russian system. Insiders end with twice as much per point as outsiders, against eight to nine times as much. Much of this gap is a matter of size, since that system sold insiders 51 percent of a firm and our base design sells them 25, but with blocks of equal size the design still leaves outsiders about a third more. The results change little with luck or with the behavior we assume for insiders. They are shares of what investors pay, so they depend on competition among investors, which we assume.

The paper is part theory and part engineering, with propositions that hold in any economy and a simulation that carries out the whole sale. Section~\ref{sec:background} gives the background, and Section~\ref{sec:setting} states the setting and the seven objectives. Section~\ref{sec:design} presents the design and its propositions. Sections~\ref{sec:base} and~\ref{sec:robustness} report the simulation and its robustness, and Section~\ref{sec:discussion} discusses the limitations.

\section{Background}\label{sec:background}

On December 26, 1991 the Soviet Union, once the second-largest economy in the world, ceased to exist. What followed was one of the largest economic transitions in modern history, a radical turn from a planned, socialist economy to a free-market world that few who lived through it knew how to navigate. Each state that came out of the collapse faced a deep crisis and one of the biggest problems of economic design ever posed: how to make this transition, and who should own its firms. Several gave the same answer and handed a large part of their firms to their citizens. Russia's program, the largest, held more than 4,000 voucher auctions in its first nine months, and over a quarter of Russia's industrial workers came to work for private firms. Below we describe why it was chosen and how it worked, using a study by economists who helped to design it \cite{bsv1994}.

\subsection{Mass Privatization and the Case for Vouchers}\label{sec:case}

Governments normally privatize by selling firms for cash. A sale puts a firm in the hands of the buyer who values it most, and it pays the state \cite{bsv1994}. Russia could not do this, because the money was not there. The state had owned nearly everything, so there was a great deal for sale and very little private wealth to buy it with. Inflation reached about 2,500 percent in 1992 \cite{fsv1996}, and what households had saved was almost all wiped out \cite{bkt2000}. What wealth remained sat with a few people, former communist officials and black-market businessmen among them. A sale for cash would have drawn few bidders and low prices, and the public had no wish to see state firms go cheaply to such buyers. There were also too many firms. Russia had over 25,000 to privatize, and sold a few a month they would have taken a century \cite{bsv1994}.

Such conditions required \emph{mass privatization}, the rapid transfer of a large part of a country's state-owned firms to its population, almost free of charge \cite{bsv1994}. It gives every citizen a share of the wealth, and that won privatization the public and political support it needed \cite{bsv1994}. One thing was still missing, a way for citizens without cash to take up shares. What they did have was a claim. Under socialism no one owned a firm directly, and by law state property belonged to all the people. A \emph{voucher} is this claim in usable form. The state gives one to every citizen, and it can be spent only on shares of the firms being privatized.

Those who worked in the firms being privatized were a case apart, the managers above all.  Managers ran a firm before the sale and would often run it afterwards, so managers who expected nothing from a sale could delay it, keep from buyers what they needed to know, or run the firm down and move its assets elsewhere. Russia could not force privatization on unwilling managers \cite{bkt2000}. It had to be voluntary, and managers came forward once they saw that they could gain from it \cite{bsv1994}. Almost every country therefore gave the managers and workers of a firm shares in it on special terms. The rule behind this is that a program has to give such groups more than the average citizen, and the average citizen still has to get something \cite{bsv1994}. Both demands return as objectives in Section~\ref{sec:objectives}.

\subsection{The Russian System}\label{sec:russia-rules}

The Russian rules were written around what managers would accept \cite{bsv1994}. The managers and workers of a firm came first and chose among three options. In 78 percent of the firms they took the one that let them buy 51 percent of the shares at 1.7 times the firm's book value of July 1992, payable in cash, in vouchers or out of the firm's retained earnings \cite{bsv1993}.

Every Russian was offered one voucher with a face value of 10,000 rubles \cite{bsv1993}. A holder could sell the voucher for cash, place it with one of the new voucher funds in exchange for the fund's shares, or bid it for the shares of a firm \cite{bsv1994}. In a typical firm up to 30 percent of the shares were sold for vouchers at auction, and about a fifth stayed with the state \cite{bsv1993}.

The auction had to work for millions of bidders who knew very little about the firms. Book values were no guide, since the market value of a firm could be anywhere between zero and 100 times its book value. The standard bid therefore named no price. A bidder handed in vouchers for a firm, and the shares on offer were divided in proportion to the vouchers that came,
\begin{equation}\label{eq:voucher}
  x_i \;=\; S\,\frac{b_i}{D}, \quad\text{that is,}\quad
  \words{shares a bidder receives} \;=\; \words{shares on offer} \times \frac{\words{vouchers the bidder hands in}}{\words{all vouchers handed in}} .
\end{equation}
With 1,000 shares on offer and 40 vouchers handed in, each voucher buys 25 shares. With 4,000 vouchers, each buys a quarter of a share \cite{bsv1994}. Every bidder receives shares, and nobody knows the price of a share, $D/S$ vouchers, before the auction is over. A bidder could instead name a quantity and a highest price, but hardly anyone did (Section~\ref{sec:failures}).

\subsection{What Went Wrong}\label{sec:failures}

The record of what went wrong has seven points, most of them failures of the voucher or of the voucher auction. Each returns as an objective of our design in Section~\ref{sec:objectives}.

No firm had a price when citizens bid for it, and the mechanism failed to reveal any firm's true value. Informed investors were to name prices in their bids, but fewer than 2 percent of the bidders did so \cite{bsv1994}. By \eqref{eq:voucher} the price of a share depended only on how many vouchers came. The insiders' price was no guide either, since it rested on book values from the middle of the 1992 inflation, and some of the system's own designers called it very low next to the market value of the assets \cite{bsv1993}.

The voucher left citizens with little. Individuals and voucher funds together held about a fifth of the typical firm \cite{bkt2000}. A citizen who preferred cash could sell the voucher, but nothing kept the price near its value, and within two months of the issue vouchers traded 60 percent below their face value \cite{bsv1994}. Among the buyers were large investors, who collected blocks of vouchers and turned them into blocks of shares \cite{bsv1994}, and managers, who often paid with money taken from their own firms \cite{bkt2000}. The state received next to nothing, since it had chosen to hand the assets over almost free of charge \cite{bsv1994}.

No auction set the insiders' stake. Its size was fixed by the option they chose and its price by a book value, so their own bids decided neither. When the auctions were over, managers and workers held 60 to 65 percent of the typical firm, and managers controlled most firms \cite{bkt2000}. The auction rule also gave insiders a reason to keep other bidders out. By \eqref{eq:voucher}, every voucher that stays away leaves more shares for those that come. Some auctions were held in places that were hard to reach, or were announced or moved at the last minute. In some cases phone lines and flights into the city failed shortly before the auction, or armed guards turned unwanted bidders away \cite{bkt2000}.

\subsection{Scope of the Paper}\label{sec:scope}

This paper proposes a solution to the central problem of mass privatization, the sale itself.  By what rules should state firms pass to private owners when citizens have almost no money and no market has ever priced a firm? We answer with one mechanism for the whole sale. It prices every firm, pays citizens in cash, sells insiders a stake and keeps the rest in a fund for all citizens. Its rules answer the failures on record, rest on auction theory and are tested in a simulated economy.

We take another major step of this transition, corporatization, as done. It makes a state enterprise a joint-stock company with a charter, a board of directors and a known number of shares, all state-owned at first, as Russia ordered in 1992 for large and medium-sized firms \cite{bsv1993}. The design is for commercial firms that pass a size test, a minimum number of employees. Small businesses, natural resources and utilities take other routes, as in Russia \cite{bsv1993,bkt2000}, and so do land and housing. What follows the sale, above all how the firms are governed, lies outside the paper.

\section{Setting and Objectives}\label{sec:setting}
Before any rule for this mass privatization process is chosen, we need to define who takes part, what each party wants, how an outcome is valued and the seven objectives on which a system is judged. Section~\ref{sec:russia-sim} applies this valuation and these objectives to the rebuilt Russian system as well.

\subsection{Participants and What They Value}\label{sec:participants}

The state owns $J$ firms and is about to transfer them to private owners. Firm $j$ has a book value $K_j$. We take it to be what the firm's land, buildings and equipment would fetch if they were sold piece by piece, so it says little about what the firm is worth as a business. It matters here as a lower bound, since whoever owns the assets can always sell them.

There are $N$ citizens, and each of them holds vouchers (Section~\ref{sec:case}). We count vouchers in points, as the Czech system did \cite{bsv1994}, and from here on we speak of a citizen's \emph{points} where the historical record speaks of vouchers. Citizen $i$ holds $B_i$ points, and all citizens together hold $V = \sum_i B_i$. Points measure entitlement. One point stands for $1/V$ of every firm. The number of points each citizen receives is decided before the sale and is taken as given.

Citizens are of two kinds. The people who work in firm $j$, managers and workers alike, are its \emph{insiders}, and we write $\Ins{j}$ for them. A citizen who works in none of the $J$ firms is an \emph{outsider}. Together the insiders of all firms hold the share $\psi$ of all points. What separates the two kinds is knowledge. An insider sees the firm from within and has a private view of its worth. Insider $i$ values the whole firm at $\theta_i$ times its cash price, which is the value that investors put on it and is defined in Section~\ref{sec:yardstick}. An insider with $\theta_i$ above one believes that investors underrate the firm. Outsiders have no such view of any firm and no practical means of forming one.

\emph{Investors} are the third group. They are not citizens and receive no points, but they have cash, which citizens lack, and valuing firms is their business. An investor has a private value $v$ for a block of shares in firm $j$, the most the investor would pay. No one else knows it, and it does not depend on what others think. Buying the block at a price $P$ leaves the investor with $v - P$, and not buying leaves nothing. We assume that no investor values a block below its share of the firm's book value. 

Citizens hold claims and very little money (Section~\ref{sec:case}), so a unit of cash is worth more to them than a claim of equal value that cannot be spent. We write $\cv \ge 1$ for the worth of a unit of cash to a citizen, the same for everyone. A citizen's payoff thus has three parts: cash at $\cv$ per unit, shares of the citizen's own firm at $\theta_i$ times their cash price, and any other claim at cash prices.

\subsection{How an Outcome Is Valued}\label{sec:yardstick}

A privatization ends with cash, shares and claims on funds spread over many hands, and to compare two systems we need a single way of valuing such an outcome. Book value prices a firm's assets and not the business. Private values are known only to those who hold them and cannot be added up by anyone else. That leaves the price that people with their own money at stake are willing to pay.

We call it the firm's \emph{cash price} and write $\pz{j}$ for it. It is the market's valuation of the whole firm, taken from the price that competing investors pay for a block of it. If the winning investor pays 30 for a block of 30 percent, the firm's cash price is 100. Our design holds an auction that produces this price for every firm, and Section~\ref{sec:round1} gives its rules. A system that holds no such auction leaves its firms without a cash price. What those investors would have paid still measures what its firms were worth, so we value the outcome of such a system at the same prices.

\begin{assumption}[One share, one price]\label{ass:oneprice}
Every share of firm $j$ is worth the same whoever holds it, and the whole firm is worth its cash price $\pz{j}$.
\end{assumption}

The assumption sets aside the premium a buyer may pay for control and the discount a small shareholder may have to accept. What remains is one question that can be put to any system: who ends with how much of the value that investors place on the firms? Three quantities answer it.
\begin{align}
  \qs &\;=\; \frac{\sum_j \pz{j}}{V} \;=\; \frac{\words{cash price of all firms}}{\words{all points}}
      && \text{the value of a point} \label{eq:qstar}\\[4pt]
  y_i &\;=\; \words{cash} \;+\; \words{shares at cash prices} \;+\; \words{claims on a fund}
      && \text{the wealth of citizen $i$} \label{eq:wealth}\\[4pt]
  r_i &\;=\; \frac{y_i}{\qs B_i} \;=\; \frac{\words{wealth of citizen $i$}}{\words{value of the points citizen $i$ received}}
      && \text{value per point} \label{eq:rpoint}
\end{align}
Wealth is what a citizen holds once the system has run its course, with cash counted at face value and a claim on a fund at the cash-price value of the shares behind it. At $r_i = 1$ the citizen ended with exactly that value, and below one part of it went to someone else.

For a group of citizens we divide the group's wealth by the value of its points. We write $\bar r$ for all citizens, $\rout$ for outsiders and $\rins$ for insiders, and call $R = \rins / \rout$ the \emph{insiders' premium}.

Wealth in this sense leaves out $\theta_i$, because an insider's own opinion of the firm is not something a system hands out, and it counts a unit of cash as one. Counting cash at $\cv$ instead changes none of the comparisons below (Appendix~\ref{app:results}).
\subsection{Objectives and Measures}\label{sec:objectives}

We judge a system on seven objectives (Table~\ref{tab:objectives}). Each answers something that mass privatization, under the Russian and other Eastern European auction systems, failed to deliver or chose to give up.

\begin{table}[!htb]
\centering
\caption{The seven objectives and their measures.}\label{tab:objectives}
\small
\begin{tabularx}{\linewidth}{@{}>{\raggedright\arraybackslash}p{1.25in}>{\raggedright\arraybackslash}X>{\raggedright\arraybackslash}p{2.45in}@{}}
\toprule
Objective & What it requires & How it is measured \\
\midrule
1. Market valuation & A competitive market values every firm before citizens commit their points. & Argued from the rules: are firms priced before any point is spent? \\
2. Fair share & Outsiders, who cannot judge any firm, keep the value of their points, and all of them fare alike. & $\bar r$ for all citizens and $\rout$ for outsiders, the lowest and the highest $r_i$ among outsiders, and the insiders' premium $R$. \\
3. Cash at fair value & A citizen who prefers cash to shares can sell points at their full value. & Cash received for a point sold, over the value of a point $\qs$. \\
4. Revenue to the state & The sale raises cash from investors, and the state keeps a set share of it. & Cash raised and the state's part, over $\sum_j \pz{j}$. Shares the state keeps. \\
5. Insiders' claim & Insiders obtain a stake in their own firm first and at a discount. Its size is limited, and their own bids set its price. & What insiders pay for their shares, over the value of these shares at cash prices. \\
6. Limited concentration & Insiders hold at most a set part of their firm, and the sale adds little inequality to that of the points. & Insiders' shares at cash prices over $\sum_j \pz{j}$. Gini index of wealth less that of points. Wealth share of the richest 1 percent. \\
7. Robustness to manipulation & No participant profits from bidding below value, from keeping other bidders away, or from moving a price. & Argued from the rules, with the cap on what a point buys when other bidders stay away. \\
\bottomrule
\end{tabularx}
\end{table}

The first and the last objective depend on the rules of a system and not on how one sale turns out, so we argue them where each rule is stated.  The other five are measured on the outcome with the yardstick of Section~\ref{sec:yardstick}, so they can be computed for any system run on the same firms and citizens, and Section~\ref{sec:sim-score} reports them for both systems. Objectives 2 and 5 pull against each other, since whatever insiders receive above the average is value that outsiders do not receive (Section~\ref{sec:frontier}).

\section{The Design}\label{sec:design}

The Russian system let citizens spend their vouchers before anyone had put a price on a firm. Our design turns the order around. Those who have cash and can value a firm bid first, and each later step is tied to the price they pay. Investors bid cash for a block of each firm, insiders bid points for a block of their own firm, and outsiders never bid. All proofs are in Appendix~\ref{app:proofs}.

\subsection{Overview}\label{sec:overview}

Every firm is cut in the same way into three blocks. The \emph{cash block} is sold to investors, the \emph{insiders' block} to the people who work in the firm, and the \emph{fund block} is held by a fund for all citizens. Their sizes $a$, $w$ and $s$ add up to one and are the same for every firm, so no official decides anything firm by firm. The base sizes are 30, 25 and 45 percent, and Section~\ref{sec:sim-economy} gives the reasons for the split.

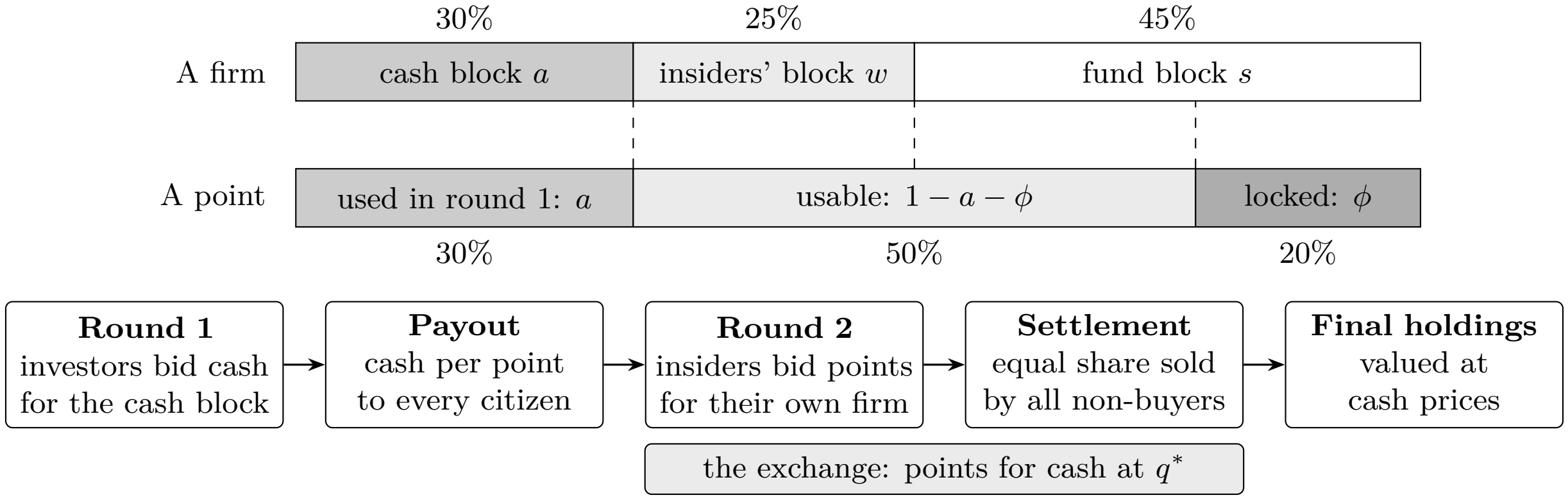
\begin{figure}[H]
\centering
\begin{tikzpicture}[x=11.6cm, y=1cm, font=\footnotesize]
  \node[anchor=east] at (-0.015,1.60) {A firm};
  \draw[fill=black!20] (0,1.3) rectangle (0.30,1.9);
  \draw[fill=black!8]  (0.30,1.3) rectangle (0.55,1.9);
  \draw               (0.55,1.3) rectangle (1.00,1.9);
  \node at (0.15,1.60)  {cash block $a$};
  \node at (0.425,1.60) {insiders' block $w$};
  \node at (0.775,1.60) {fund block $s$};
  \node[above] at (0.15,1.9)  {30\%};
  \node[above] at (0.425,1.9) {25\%};
  \node[above] at (0.775,1.9) {45\%};
  \node[anchor=east] at (-0.015,0.30) {A point};
  \draw[fill=black!20] (0,0) rectangle (0.30,0.6);
  \draw[fill=black!8]  (0.30,0) rectangle (0.80,0.6);
  \draw[fill=black!32] (0.80,0) rectangle (1.00,0.6);
  \node at (0.15,0.30) {used in round 1: $a$};
  \node at (0.55,0.30) {usable: $1 - a - \phi$};
  \node at (0.90,0.30) {locked: $\phi$};
  \node[below] at (0.15,0)  {30\%};
  \node[below] at (0.55,0)  {50\%};
  \node[below] at (0.90,0)  {20\%};
  \foreach \t in {0.30,0.55,0.80} \draw[dashed] (\t,0.6) -- (\t,1.3);
\end{tikzpicture}

\medskip
\begin{tikzpicture}[x=1cm, y=1cm,
  box/.style={draw, rounded corners=2pt, align=center, text width=2.72cm, minimum height=1.3cm, inner sep=2pt, font=\footnotesize},
  arr/.style={-{Stealth[length=5pt]}, semithick}]
  \node[box] (r1) at (0,0)     {\textbf{Round 1}\\investors bid cash\\for the cash block};
  \node[box] (po) at (3.3,0)   {\textbf{Payout}\\cash per point\\to every citizen};
  \node[box] (r2) at (6.6,0)   {\textbf{Round 2}\\insiders bid points\\for their own firm};
  \node[box] (st) at (9.9,0)   {\textbf{Settlement}\\equal share sold\\by all non-buyers};
  \node[box] (fh) at (13.2,0)  {\textbf{Final holdings}\\valued at\\cash prices};
  \foreach \u/\v in {r1/po, po/r2, r2/st, st/fh} \draw[arr] (\u) -- (\v);
  \draw[rounded corners=2pt, fill=black!8] ($(r2.south west)+(0,-0.16)$) rectangle ($(st.south east)+(0,-0.68)$);
  \node[font=\footnotesize] at ($(r2.south)!0.5!(st.south)+(0,-0.42)$) {the exchange: points for cash at $\qs$};
\end{tikzpicture}
\caption{The split of a firm and of a point at the base sizes, and the five steps of the design.}\label{fig:sequence}
\end{figure}

A point is a claim on $1/V$ of every firm, so when a part of every firm is sold, the same part of every point is used up (Figure~\ref{fig:sequence}). Round 1 sells the part $a$ of every firm, so the part $a$ of every point is turned into cash and no longer stands for shares. A second part, $\phi$, is \emph{locked}. It stays in the fund and can never be bid. What is left are the \emph{usable points},
\begin{equation}\label{eq:usable}
  \BU{i} \;=\; (1 - a - \phi)\,B_i \;=\; \words{the usable points of citizen $i$} .
\end{equation}
The lock makes sure that every citizen, an insider who bids everything included, keeps part of the claim spread over all firms. Locked points are claims that the fund holds for citizens, so the lock cannot be larger than the fund block, $\phi \le s$. The base lock is 20 percent, which leaves half of every point usable. The sale runs in the five steps of Figure~\ref{fig:sequence}, and each step runs once for all firms.

Citizens need not hold the same number of points. The state sets them beforehand, for example by a published formula of personal facts such as years worked and education, and every rule below holds whatever they are. The citizens who hold points are the people who work or have worked in the economy. A child holds none, but the number of children can add to a parent's points. If the formula multiplies such facts, the logarithm of a citizen's points is a sum of several terms, and a sum of this kind is generally close to normally distributed. Points are then close to lognormal, with most citizens near the middle and a few far above it.

\subsection{Round 1: The Ascending Clock Auction}\label{sec:round1}

The format is the ascending clock auction, or Japanese button auction, after a variant used in Japan. A clock shows a rising price, and a bidder decides only when to leave. These are the rules.
\begin{enumerate}[leftmargin=2.2em,itemsep=1pt,topsep=4pt]
  \item Each firm has one auction for its whole cash block. All $J$ auctions run at the same time.
  \item The price opens at the reserve $aK_j$, the block's share of the firm's book value, and rises continuously. It is stated and paid in a hard currency that the state names before the sale.
  \item An investor may leave at any moment and cannot return. Investors see the price and how many bidders are left, never who they are.
  \item The last investor left wins the block and pays the price at which the last rival left. If the last investors leave at the same price, one of them wins by lot and pays that price. A lone investor pays the reserve. If no investor bids, the block is not sold and goes to the fund, and the firm's cash price is set at its book value.
  \item A firm's officers and directors may not bid for it. Every exit price and the winner are published.
\end{enumerate}
Write $P_j$ for the cash that the winner pays for the cash block of firm $j$. The cash price of the firm, introduced in Section~\ref{sec:yardstick}, is this payment scaled up to the whole firm,
\begin{equation}\label{eq:cashprice}
  \pz{j} \;=\; \frac{P_j}{a} \;=\; \frac{\words{cash paid for the cash block of firm $j$}}{\words{size of the cash block}} .
\end{equation}
It comes from round 1 alone and is never revised. From here on we take every block as sold.

How should an investor bid? As in any ascending auction with private values, the answer does not depend on what the others do, because an investor's own exit decides only whether the investor wins and never the price that a winner pays.

\begin{proposition}[Truthful bidding]\label{prop:dominant}
In the ascending clock auction, staying in until the price reaches one's own value and leaving at that price is a dominant strategy: whatever the rivals do, no other plan earns more. When all investors bid this way, the one with the highest value wins the cash block of firm $j$ and pays the second-highest value, or the reserve $aK_j$ if no other investor bids. The cash price is then at least the book value, $\pz{j} \ge K_j$.
\end{proposition}

Round 1 settles the first objective. Every firm is valued by investors who bid against each other with their own money, before any citizen commits a point. The auction can only reveal what the investors who come are willing to pay, and a single bidder pays only the reserve.

\subsection{The Payout and the Exchange}\label{sec:payout}

Round 1 raises $\sum_j P_j$ in cash. The state keeps the share $\tx$ of it as tax and pays the rest to citizens at once, the same amount for every point,
\begin{equation}\label{eq:payout}
  m_0 \;=\; \frac{(1-\tx)\sum_j P_j}{V} \;=\; (1-\tx)\,a\,\qs ,
\end{equation}
where the second form uses $P_j = a\,\pz{j}$ from \eqref{eq:cashprice} and the value of a point \eqref{eq:qstar}. Citizen $i$ receives $m_0 B_i$, which at the base tax of 25 percent is 22.5 percent of the value of the citizen's points. Nobody has to sell anything to obtain cash, the scarce good in this economy, and the state is paid out of the sale itself. Its share, the measure of the fourth objective, is a setting of the design and not an outcome. All of this cash is the hard currency of round 1, which investors bring into the economy. Local money can lose much of its worth before the settlement, as it did in Russia in 1992 (Section~\ref{sec:case}).

The value $\qs$ is also the one rate at which points and cash ever change hands in the design. We call this arrangement \emph{the exchange}. It lets insiders who bid in round 2 add points, so that a block can sell out although some colleagues stay away. It is not an auction, and it has four rules.
\begin{enumerate}[leftmargin=2.2em,itemsep=1pt,topsep=4pt]
  \item The rate is $\qs$ in cash for one point, fixed by round 1 and published before any point is spent.
  \item Only insiders who bid in round 2 may buy points, since round 2 is the only place where a point can be spent. A buyer pays with their own payout and spends either all of it or none.
  \item Investors may not buy points, directly or through anyone else.
  \item The exchange holds the buyers' cash until round 2 is over. The settlement of Section~\ref{sec:settlement} then decides who the sellers are.
\end{enumerate}
Each of these limits closes a channel through which vouchers were bought up in the Russian system (Section~\ref{sec:failures}). A buyer who spends the payout $m_0 B_i$ obtains
\begin{equation}\label{eq:mu}
  e_i \;=\; \frac{m_0 B_i}{\qs} \;=\; (1-\tx)\,a\,B_i \;=\; \mu\,\BU{i}, \qquad \mu \;=\; \frac{(1-\tx)\,a}{1 - a - \phi} ,
\end{equation}
extra points, by \eqref{eq:payout} and \eqref{eq:usable}. The ratio $\mu$ is the number of points a buyer adds for each usable point already held. At the base sizes it is $0.225 / 0.5 = 0.45$.

\subsection{Round 2: The Proportional Auction with a Floor}\label{sec:round2}

Insiders can stop a privatization, so they have to be given a stake (Section~\ref{sec:case}). Round 2 gives it to them in their own firm, ahead of everyone else and at a discount. It keeps the rule \eqref{eq:voucher} of the voucher auctions, known as the proportional auction \cite{baekagel2022}, in which nobody has to name a price and every point buys the same slice. Its weakness is the one recorded in Section~\ref{sec:failures}: the fewer points are handed in, the more each of them buys. We add a lowest price to it, the \emph{floor}. These are the rules.

\begin{enumerate}[leftmargin=2.2em,itemsep=1pt,topsep=4pt]
  \item Each firm has one auction for its insiders' block. All run at the same time, on sealed forms. Only the firm's own insiders may bid, with usable points and points bought on the exchange.
  \item Before the forms are handed in, each firm publishes its floor. It is the number of usable points held by all its insiders, whether they are going to bid or not,
  \begin{equation}\label{eq:floor}
    \VU{j} \;=\; \sum_{i \in \Ins{j}} \BU{i} .
  \end{equation}
  \item Each insider hands in one form with one of three choices. To \emph{stay out} is to bid nothing and keep points and payout. To \emph{join} is to bid every usable point. A joiner may also \emph{buy}, which is to spend the whole payout on extra points at the exchange and bid them as well.
  \item The block sells for all points bid or for the floor, whichever is larger. Shares go to the bidders in proportion to their points.
  \item If the bids fall short of the floor, the unsold part of the block goes to the fund.
\end{enumerate}
Let $b_i$ be the points that insider $i$ bids and $D_j = \sum_{i \in \Ins{j}} b_i$ all points bid for firm $j$. Rule 4 then reads
\begin{align}
  \pi_j &\;=\; \frac{\max\{\VU{j},\ D_j\}}{w} && \text{the price of the whole firm, in points} \label{eq:price}\\[3pt]
  k_j &\;=\; \max\Big\{1,\ \frac{D_j}{\VU{j}}\Big\} && \text{the crowding of the block} \label{eq:crowding}\\[3pt]
  x_i &\;=\; \frac{b_i}{\pi_j} && \text{the share of the firm that insider $i$ receives.} \label{eq:share}
\end{align}
The price is stated for the whole firm, so that $x_i$ is at once a share of the firm. \emph{Crowding} says how far the bids push the price above the floor, and it equals one until the bids exceed the floor.

Numbers show how the rule works. Take a firm with a floor of 100 points and an insider who bids 30. If colleagues buy extra points and all bids come to 120, the 30 points buy $30/120$ of the block. If colleagues stay away and the bids come to only 80, the price stays at the floor. The insider receives $30/100$ of the block, and the fifth of the block that nobody bid for goes to the fund. Without a floor the same bid would have bought $30/80$ of the block. More bids make every point buy less, but fewer bids never make it buy more than it buys at the floor.

\begin{proposition}[The floor]\label{prop:floor}
Whatever the insiders of firm $j$ bid, they together receive
\begin{equation}\label{eq:sold}
  X_j \;=\; \sum_{i \in \Ins{j}} x_i \;=\; w \min\Big\{1,\ \frac{D_j}{\VU{j}}\Big\} \;\le\; w
\end{equation}
of the firm, and one point bid buys
\begin{equation}\label{eq:cap}
  \frac{w}{(1+\mu)\,\VU{j}} \;\le\; \frac{x_i}{b_i} \;\le\; \frac{w}{\VU{j}}
\end{equation}
of it. Without the floor a point would buy $w / D_j$, which grows without bound as the bids fall. With the other bids held fixed, the share of an insider never falls when the insider bids more points.
\end{proposition}

Insiders can therefore never end with more than the part $w$ of their firm, which is the limit on their stake that the fifth and the sixth objective ask for, and holding points back never brings a larger share, which is why the form can ask a joiner for every usable point. The bounds in \eqref{eq:cap} are the answer to the weakness of the voucher auction, with one qualification. When a block is crowded, fewer bidders do bring its price down, but only back to the floor, so what a point buys rises by a factor of at most $1 + \mu$, 1.45 at the base sizes. The shares that nobody paid for go to the fund.

\subsection{The Insider's Choice and the Size of the Block}\label{sec:deal}

Rule 3 leaves every insider two decisions, whether to join and whether to buy. An insider of firm $j$ knows the rules, the published numbers $\pz{j}$, $\qs$ and $\VU{j}$, and their own points, payout and valuation $\theta_i$, but not what the other insiders write on their forms. The published numbers say how good the offer is. The insiders' block of firm $j$ is the part $w$ of a firm with cash price $\pz{j}$, and at the floor it costs $\VU{j}$ points worth $\qs$ each. We call the ratio \emph{the deal} in firm $j$,
\begin{equation}\label{eq:deal}
  \delta_j \;=\; \frac{w\,\pz{j}}{\VU{j}\,\qs} \;=\; \frac{\words{value of the insiders' block at the cash price}}{\words{value of the points it costs at the floor}} .
\end{equation}
A deal of 2 means that at the floor a point buys shares worth twice the point.

What the insider cannot know is how crowded the block will be. Suppose it ends with a crowding of $k$. A point bid then buys $w / (k \VU{j})$ of the firm, which insider $i$ values at $\theta_i$ times its cash price, that is, at $\theta_i\,\delta_j / k$ times the value of the point. A bought point costs $\qs$ in cash, and a unit of cash is worth $\cv$ to a citizen. Buying therefore pays when $\theta_i\,\delta_j / k \ge \cv$. The gain is the same for every point, which is why the exchange offers all or nothing. With rule 3 the bid of an insider is
\begin{equation}\label{eq:bid}
  b_i \;=\;
  \begin{cases}
    0 & \text{if insider $i$ stays out,} \\[2pt]
    \BU{i} & \text{if insider $i$ joins and expects } \theta_i\,\delta_j / k < \cv , \\[2pt]
    (1+\mu)\,\BU{i} & \text{if insider $i$ joins and expects } \theta_i\,\delta_j / k \ge \cv ,
  \end{cases}
\end{equation}
where $k$ is the crowding that the insider expects. One insider is small next to the firm, so their own purchase hardly moves the crowding, but the insider still has to guess what the colleagues will do. Unlike round 1, round 2 has no dominant strategy, no bid that is best whatever the others do. The theory leaves open who joins and what crowding insiders expect, and Section~\ref{sec:base} makes both specific.

The deal differs from firm to firm, because investors pay more for some firms than for others, but its average is pinned down by the sizes of the design. The floors \eqref{eq:floor} of all firms add up to the usable points of all insiders, $(1-a-\phi)\,\psi V$, and the blocks on offer are worth $w\,\qs V$. The average deal, with each firm weighted by its floor, is therefore
\begin{equation}\label{eq:nogift}
  \delta \;=\; \frac{w}{\wn} , \qquad \wn \;=\; (1 - a - \phi)\,\psi .
\end{equation}
We call $\wn$ the \emph{no-gift block}. A block of that size sold at the floor gives nothing away, and everything above it is the gift that buys the insiders' consent. The deal is therefore the policy choice, and the size of the block follows from it, $w = \delta\,(1 - a - \phi)\,\psi$. We call this the \emph{block rule}.

\subsection{The Settlement and the Fund}\label{sec:settlement}

When round 2 closes, the exchange holds the buyers' cash, and the points they bought have to come from someone. The settlement takes them from everyone else in equal shares, without choosing any particular seller. Let $u^0_i$ be the points citizen $i$ still holds. For an outsider and an insider who stayed out these are the locked and usable points, $(1-a)\,B_i$. For a joiner they are only the locked points, $\phi B_i$, as the rest was bid. Everyone who bought no points, joiners included, is a \emph{seller} and gives up the same share
\begin{equation}\label{eq:f}
  f \;=\; \frac{\sum_i e_i}{\sum_{i:\,e_i = 0} u^0_i} \;=\; \frac{\words{all points bought}}{\words{all points the sellers hold}}
\end{equation}
of these points for $\qs$ in cash each. Buyers sell nothing. Afterwards citizen $i$ holds $u_i$ points and $m_i$ in cash,
\begin{equation}\label{eq:after}
  (u_i,\ m_i) \;=\;
  \begin{cases}
    \big((1-f)\,u^0_i,\ \ m_0 B_i + f\,\qs\,u^0_i\big) & \text{for a seller,} \\[3pt]
    \big(u^0_i,\ \ 0\big) & \text{for a buyer.}
  \end{cases}
\end{equation}
Every point sold fetches its full value $\qs$. That is the third objective, and it holds by rule.

The points still held are claims on \emph{the fund}. The fund holds, for all citizens, the fund block of every firm and every share that round 2 left unsold, together the part $1 - a - X_j$ of firm $j$. It never bids, and over the years it sells its shares for cash, which we do not model. We value a \emph{fund point} at what the shares behind it are worth at cash prices,
\begin{equation}\label{eq:h}
  h \;=\; \frac{\sum_j (1 - a - X_j)\,\pz{j}}{\sum_i u_i} \;=\; \frac{\words{the fund's shares at cash prices}}{\words{all fund points}} .
\end{equation}
The wealth of \eqref{eq:wealth} is then complete. Citizen $i$ ends with $y_i = m_i + x_i\,\pz{j(i)} + u_i\,h$, the cash, the shares of the citizen's own firm $j(i)$ and the fund points, with $x_i = 0$ for everyone who did not join.

\begin{proposition}[The settlement]\label{prop:settlement}
Whatever anyone bids, (i) every citizen who bids nothing ends with the same value per point,
\begin{equation}\label{eq:nonbidder}
  r_i \;=\; (1-\tx)\,a \;+\; (1-a)\Big[f + (1-f)\,\frac{h}{\qs}\Big] ,
\end{equation}
and (ii) all citizens together end with $\bar r = 1 - \tx\,a$ of the value of their points.
\end{proposition}

Part (i) is the fair-share result. An outsider and an insider who stayed out are treated alike, and what a point turns into does not depend on luck or on whom one happens to sell to. The equal share is needed for it. With unequal shares, two citizens who bid nothing would end with different values per point whenever $h \ne \qs$. Part (ii) says that citizens lose only the tax. However round 2 goes, citizens as a group end with 92.5 percent of the value of their points at the base sizes, and round 2 and the settlement only move value between them. The insiders' discount is paid through the fund. Each unit of value that insiders receive above what they pay lowers the worth of the fund by the same amount, so the holders of fund points bear it in proportion to their points.

The sellers can always cover the buyers, $f \le 1$, as long as insiders hold less than about three quarters of all points at the base sizes. A point sold brings $\qs$ in cash, and a point kept is a fund point worth $h$, which lies below $\qs$ whenever insiders buy at a discount. Selling then costs a seller nothing. At the fixed rate it is the sellers who are rationed, and each of them would gladly sell more.

\subsection{The Frontier}\label{sec:frontier}

Insiders receive a discount, and the other citizens pay for it. One identity says how much.

\begin{proposition}[The frontier]\label{prop:frontier}
For any outcome that is valued with the yardstick of Section~\ref{sec:yardstick}, $\bar r = \psi\,\rins + (1-\psi)\,\rout$, and therefore, with the insiders' premium $R$,
\begin{equation}\label{eq:frontier}
  \rout \;=\; \frac{\bar r}{1 + \psi\,(R - 1)} .
\end{equation}
\end{proposition}

The first statement says that insiders and outsiders together are all citizens, each group counted by its points, and the second puts $\rins = R\,\rout$ into it. No rule of any auction is used, so the identity holds for our design and the Russian system alike, each with its own average $\bar r$. Outsiders keep the average only when $R = 1$, and every step up in the premium moves them down the curve.

\begin{figure}[!htb]
\centering
\begin{tikzpicture}
\begin{axis}[
  width=0.72\linewidth, height=4.4cm,
  xmin=0.9, xmax=3.75, ymin=0.58, ymax=0.99,
  axis lines=left,
  xlabel={Insiders' premium, $R$},
  ylabel={Outsiders' value per point, $\rout$},
  xtick={1,1.5,2,2.5,3,3.5},
  ytick={0.6,0.7,0.8,0.9},
  tick label style={font=\footnotesize},
  label style={font=\footnotesize},
  clip=false,
]
  \addplot[domain=0.9:3.62, samples=2, dashed] {0.925};
  \addplot[domain=1:3.62, samples=120, thick] {0.925/(1+0.2*(x-1))};
  \addplot[only marks, mark=*, mark size=1.7pt] coordinates
    {(1.000000,0.925000) (1.336538,0.866667) (1.721649,0.808333) (2.686747,0.691667) (3.302632,0.633333)};
  \addplot[only marks, mark=square*, mark size=2.3pt] coordinates {(2.166667,0.750000)};
  \node[anchor=south west, font=\footnotesize] at (axis cs:2.75,0.927) {the average, $\bar r = 0.925$};
  \node[anchor=south west, font=\footnotesize] at (axis cs:1.01,0.929) {10\%};
  \node[anchor=south west, font=\footnotesize] at (axis cs:1.345,0.868) {15\%};
  \node[anchor=south west, font=\footnotesize] at (axis cs:1.73,0.810) {20\%};
  \node[anchor=south west, font=\footnotesize] at (axis cs:2.18,0.752) {25\% (the base block)};
  \node[anchor=south west, font=\footnotesize] at (axis cs:2.695,0.693) {30\%};
  \node[anchor=south west, font=\footnotesize] at (axis cs:3.31,0.635) {35\%};
\end{axis}
\end{tikzpicture}
\caption{The frontier between the insiders' premium and the outsiders' value per point.}\label{fig:theory}
\end{figure}
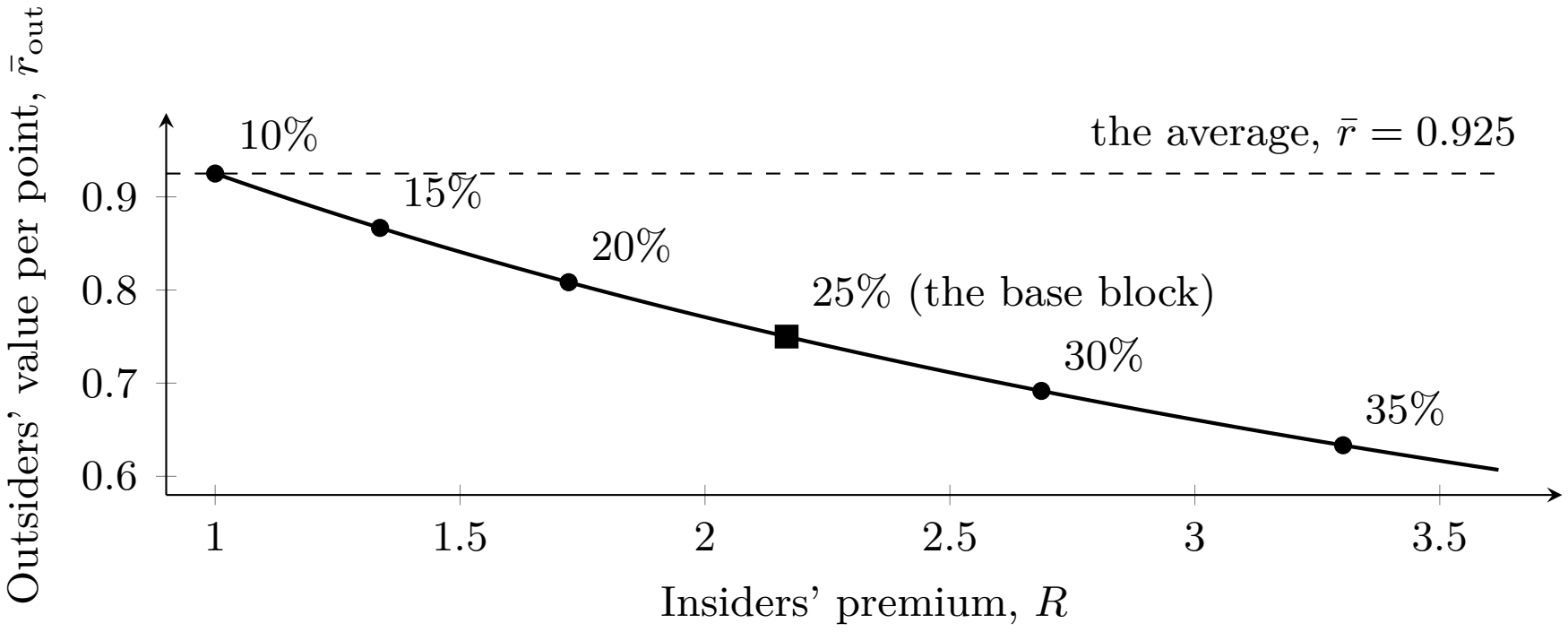

Figure~\ref{fig:theory} draws the frontier \eqref{eq:frontier} for the average of the base sizes, 0.925, and for an economy in which insiders hold a fifth of all points, $\psi = 0.2$. Such a curve can be drawn for any economy and any policy, and the size of the insiders' block is the central lever that decides where on it a sale ends. Each dot is the \emph{floor benchmark} for one size, in which every insider joins and nobody buys points, so every block sells exactly at its floor (Appendix~\ref{app:proofs}). At the no-gift block of 10 percent both groups end at the average. The base block of 25 percent gives insiders a premium of 2.17 and leaves an outsider with three quarters of the value of a point. An actual sale does not sit exactly on these dots, because some insiders stay out and some joiners buy points, but it always lies on the curve.

\section{Simulation: The Base Economy}\label{sec:base}

The results of Section~\ref{sec:design} hold in any economy. They do not say how the bidding turns out or how much each group of citizens ends with. For that we simulate one artificial economy, a single random draw from the model set out below. Its settings are not estimated from the data of any country. They are chosen to resemble an economy in mass privatization, where insiders are a minority of the citizens and work in firms of very different size, and where bidders do not agree on what a firm is worth. We follow the design through it step by step, run the Russian system on the same economy and score both on the seven objectives.

\subsection{The Simulated Economy}\label{sec:sim-economy}

The economy has 100,000 citizens and 20 firms. A fifth of the citizens are insiders, picked at random and spread over the firms at random, so an insider holds on average as many points as an outsider. Table~\ref{tab:settings} lists every quantity that is drawn, the formula that generates it and its base setting. Each $z$ in the table is a separate draw from the standard normal distribution.

\begin{table}[!htb]
\centering
\caption{The simulated economy: how each quantity is generated, and the base settings.}\label{tab:settings}
\small
\begin{tabularx}{\linewidth}{@{}>{\raggedright\arraybackslash}p{1.74in}>{\raggedright\arraybackslash}X>{\raggedright\arraybackslash}p{1.66in}@{}}
\toprule
Quantity & How it is generated & Base setting \\
\midrule
\multicolumn{3}{@{}l}{\emph{\textbf{The economy}}} \\
Citizens and firms & given & $N = 100{,}000$, $J = 20$ \\
Points of citizen $i$ & $B_i = 100\,\exp\big(\sigma_B z_i - \sigma_B^2/2\big)$ & $\sigma_B = 0.5$ \\
Insiders & the share $\iota$ of all citizens, picked at random & $\iota = 0.2$ \\
Insiders of firm $j$ & $L_j$ in proportion to $\exp(\sigma_L z_j)$, at least 100 & $\sigma_L = 0.8$ \\
Book value of firm $j$ & $K_j = \kappa\,L_j\,\exp\big(\sigma_K z_j - \sigma_K^2/2\big)$ & $\kappa = 1{,}000$, $\sigma_K = 0.3$ \\
\addlinespace[3pt]
\multicolumn{3}{@{}l}{\emph{\textbf{Round 1}}} \\
Investors who bid for firm $j$ & $n_j = \nmin + g_j$, $g_j$ geometric, mean $\bar n - \nmin$ & $\nmin = 2$, $\bar n = 4$ \\
An investor's value $v$ & $v = aK_j \exp(\sigma_v |z|)$ & $\sigma_v = 0.5$ \\
\addlinespace[3pt]
\multicolumn{3}{@{}l}{\emph{\textbf{Round 2}}} \\
Joining & each insider joins with probability $\eta$ & $\eta = 0.8$ \\
Valuation of joiner $i$ & $\theta_i = \exp(\sigma_\theta z_i)$ & $\sigma_\theta = 0.3$ \\
Crowding that joiners expect & $\kh = \max\{1,\ \eta\,(1+\mu)\}$ & $\kh = 1.16$ \\
Value of cash & the same for every citizen & $\cv = 1.5$ \\
\addlinespace[3pt]
\multicolumn{3}{@{}l}{\emph{\textbf{The base sizes of the design}}} \\
Sizes of the three blocks & given & $a, w, s = 0.30,\ 0.25,\ 0.45$ \\
Lock and tax & given & $\phi = 0.20$, $\tx = 0.25$ \\
\bottomrule
\end{tabularx}
\end{table}

Points are lognormal with a mean of 100, and each $\sigma$ sets how widely the quantity in its row is spread. Firm $j$ has $L_j$ insiders, between 158 and 3,401 in this draw. An investor's value never lies below the reserve, and by Proposition~\ref{prop:dominant} the investor stays in up to it. Round 1 therefore needs no assumption on behavior, and the order of the values gives every exit price.

Round 2 does need assumptions, since the theory leaves open who joins and what crowding insiders expect (Section~\ref{sec:deal}). We make three, each simple on purpose. Every insider joins with probability $\eta = 0.8$, whatever the firm and the insider's points. A joiner's valuation $\theta_i$ has nothing to do with the joiner's points or with what investors bid, and among the joiners of this draw one in ten lies below 0.68 and one in ten above 1.48. Last, every joiner expects the crowding that results if the share $\eta$ of the points joins and every joiner buys, $\kh = \max\{1,\ \eta\,(1+\mu)\}$, which is 1.16 at the base sizes. This rule of thumb errs on the side of caution, since only a firm whose turnout lies above $\eta$ can end more crowded. A joiner then buys exactly when $\theta_i\,\delta_j \ge \cv\,\kh$.

The value of cash is $\cv = 1.5$. Financial markets put a price of this order on the difference between an asset that can be spent and one that cannot. In the United States, a creditworthy company that sells a large block of its stock under a two-year ban on resale has had to price it more than 30 percent below its traded shares \cite{silber1991}, and a discount of one third means $\cv = 1.5$.

We choose the cash block, the lock and the deal, and the other two blocks follow from them. The cash block of 30 percent prices the firm and raises the cash for the payout. With that cash a buyer adds $\mu = 0.45$ points for every usable point, so a block can sell out only if the joiners hold at least 69 percent of the usable points of the firm's insiders. The lock of 20 percent leaves half of every point usable. The deal is the one judgment that the design cannot avoid, namely how much insiders must be offered to take part. We set it at 2.5, so at the floor insiders pay 40 percent of what their shares are worth. Insiders hold a fifth of the points, which makes the no-gift block 10 percent, so the block rule \eqref{eq:nogift} gives an insiders' block of 25 percent and leaves 45 percent for the fund.

The economy is one example and not a calibration, but its scale is immaterial. Every measure below is a ratio, so the mean of the points and the book value per insider only set units, and the number of citizens and of firms moves the results only in the third decimal (Section~\ref{sec:others}). Every number in this section can be recomputed from the saved files of the run (Appendix~\ref{app:code}).

\subsection{Round 1 and the Payout}\label{sec:sim-round1}

\begin{figure}[!htb]
\centering
\includegraphics[width=\linewidth]{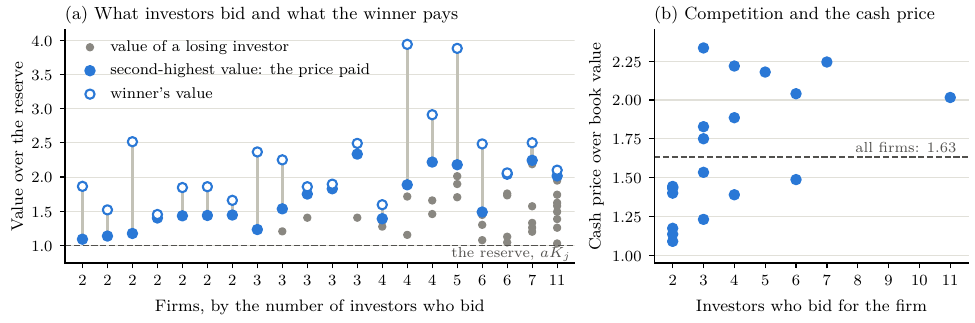}
\caption{Round 1 in the base economy.}\label{fig:sim-round1}
\end{figure}

In this draw 76 investors bid, between 2 and 11 for a firm. Figure~\ref{fig:sim-round1}(a) shows all their values as multiples of the reserve. In every firm the investor with the highest value wins and pays the second-highest value, as Proposition~\ref{prop:dominant} says, and every block sells above its reserve. Together the winners pay 71 percent of what the blocks are worth to them.

A block's price over its reserve is also the firm's cash price over its book value. Cash prices run from 1.09 to 2.34 times book value, and all firms together are valued at 1.63 times their book value. Panel (b) shows where the differences come from. The seven firms with two bidders sell at 1.30 times book value on average, and the five firms with five or more bidders at 1.99, because with more bidders the second-highest value lies higher.

The rest of round 1 is settled by the sizes of the design. The cash raised is 30 percent of the value of all firms at cash prices. The state keeps a quarter of it, and every citizen receives 22.5 percent of the value of their points in cash before any point is spent.

\subsection{Round 2}\label{sec:sim-round2}

\begin{figure}[!htb]
\centering
\includegraphics[width=\linewidth]{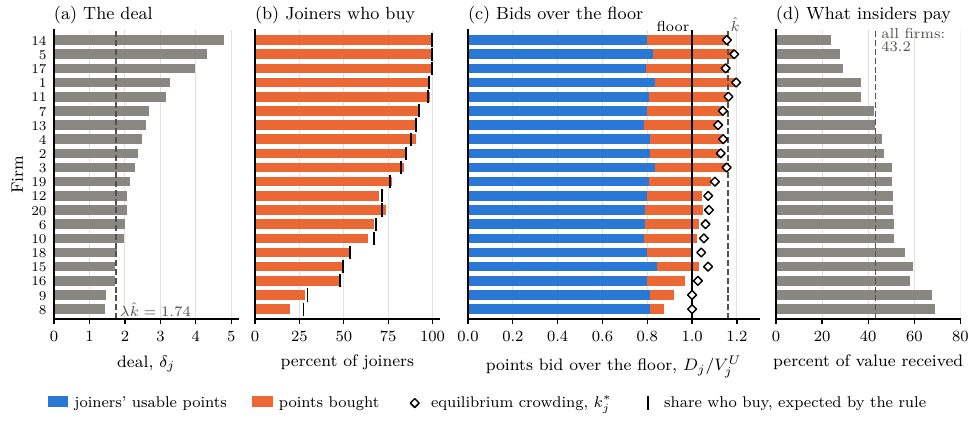}
\caption{Round 2 in the base economy, firm by firm, from the best deal down.}\label{fig:sim-round2}
\end{figure}

Of the 20,000 insiders, 16,103 join. Figure~\ref{fig:sim-round2} follows them firm by firm, from the best deal down.

The deal \eqref{eq:deal} differs widely across firms. It runs from 1.45 in firm 8 to 4.80 in firm 14, around the average of 2.51 that \eqref{eq:nogift} gives for insiders who hold 19.9 percent of all points. It is high where investors paid much for a firm relative to the points of its insiders.

The deal decides who buys. By \eqref{eq:bid} a joiner buys when $\theta_i \ge \cv\,\kh / \delta_j = 1.74 / \delta_j$. In firm 14 that is anyone who values the firm at more than 0.36 times its cash price, and 1,236 of its 1,237 joiners buy. In firm 8 it takes a valuation above 1.20 times the cash price, and 27 of 138 joiners buy. In all, 12,286 joiners buy, or 76 percent. The ticks in panel (b) mark the share that the rule implies.

Panel (c) adds up the bids. Joiners hold between 78 and 85 percent of the usable points of their firm, so the bought points decide whether a block sells out. Where nearly every joiner buys, they lift the bids to as much as 1.20 times the floor. In firms 8, 9, 16 and 18 they do not suffice. There the price stays at the floor, and between 0.7 and 12.5 percent of the block goes to the fund. In total, 16 of the 20 blocks sell out, and 98.8 percent of the shares on offer are sold.

What insiders pay follows from the deal and the crowding. The points that the insiders of firm $j$ bid are worth $\qs D_j$, and by \eqref{eq:crowding} and \eqref{eq:sold} this is the share $k_j / \delta_j$ of the value of the shares they receive. Insiders buy at a discount as long as the crowding stays below the deal. In firm 14 they pay 24 percent of what their shares are worth at cash prices and in firm 8 they pay 69 percent, as panel (d) shows. Over all firms insiders pay 43.2 percent.

\subsection{Round 2 Against Its Equilibrium}\label{sec:sim-equilibrium}

The crowding that joiners expect is a guess. How good is it, and what does a wrong guess cost? We judge it by the crowding at which the expectations of a firm's joiners come true, and Table~\ref{tab:equilibrium} sets the run against it.

\begin{table}[!htb]
\centering
\caption{Round 2 in the base economy: the run and its equilibrium.}\label{tab:equilibrium}
\small
\begin{tabularx}{0.9\linewidth}{@{}>{\raggedright\arraybackslash}Xrr@{}}
\toprule
 & The run & In equilibrium \\
\midrule
Crowding that joiners expect & 1.16 in every firm & $k^*_j$ in firm $j$ \\
Joiners who buy points & 12,286 & 13,212 \\
The same, as a share of all joiners (percent) & 76.3 & 82.0 \\
Crowding in the lowest, the median and the highest firm & 1.00, 1.10, 1.20 & 1.00, 1.11, 1.20 \\
Blocks that sell out, of 20 & 16 & 18 \\
Insiders' blocks sold (percent) & 98.8 & 99.8 \\
Insiders pay (percent of the value they receive) & 43.2 & 43.9 \\
Joiners who are too cautious & 932 & 0 \\
Joiners who are too eager & 6 & 0 \\
Cost of the wrong choices (percent of the buyers' gain) & 0.5 & 0 \\
\bottomrule
\end{tabularx}
\end{table}

Fix the insiders who join in firm $j$ and their valuations, and let $D_j(k)$ be the points they bid by \eqref{eq:bid} when all of them expect the crowding $k$. The more crowding joiners expect, the fewer of them buy, so the bids never rise with $k$, and there is a largest crowding $k^*_j \ge 1$ that joiners can expect and their bids still reach (Proposition~\ref{prop:equilibrium} in Appendix~\ref{app:proofs}). We call it the \emph{equilibrium crowding} of firm $j$. A joiner is \emph{too cautious} when buying would have paid at $k^*_j$ and the joiner did not buy, and \emph{too eager} in the opposite case. The cost of a wrong choice is the gain forgone or the loss made at $k^*_j$.

The diamonds in Figure~\ref{fig:sim-round2}(c) mark the equilibrium crowding. It runs from 1 to 1.20 across the firms, so no single guess can be right for all of them. The rule of thumb, 1.16, lies above it in 17 of the 20 firms, and joiners are too cautious far more often than too eager (Table~\ref{tab:equilibrium}). Their mistakes are cheap, however. Those who get the choice wrong are joiners for whom buying and not buying are nearly the same, and what they lose comes to 0.5 percent of what buyers gain in equilibrium. With correct expectations more joiners would buy, two more blocks would sell out, and insiders would pay slightly more, because more points would chase the same blocks.

\subsection{The Settlement and Final Holdings}\label{sec:sim-holdings}

The settlement passes the buyers' cash, 12 percent of the payout, to the 87,714 citizens who bought no points. Each of them gives up $f = 4.6$ percent of the points held and receives their full value $\qs$ for them. The fund ends with 45.1 percent of the value of all firms and owes it to 59.2 percent of all points, so a fund point is worth $h = 0.761\,\qs$. This is how the fund carries the insiders' discount.

\begin{figure}[!htb]
\centering
\includegraphics[width=\linewidth]{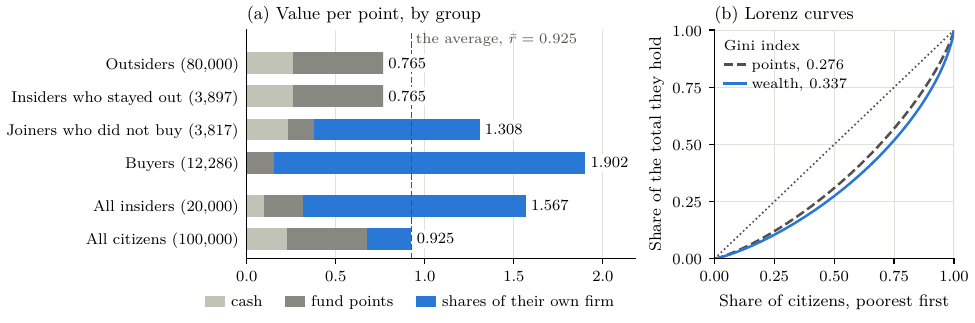}
\caption{Final holdings in the base economy.}\label{fig:sim-holdings}
\end{figure}

Figure~\ref{fig:sim-holdings}(a) shows what a point turned into, group by group. An outsider ends with 0.765 of its value, 0.257 in cash and 0.508 in fund points. An insider who stayed out ends with exactly the same, and so does every single citizen in these two groups, as \eqref{eq:nonbidder} requires. A joiner who did not buy ends with 1.308 and a buyer with 1.902, most of it in shares of their own firm. All insiders together hold 1.567 per point, which makes the insiders' premium $R = 2.05$. The floor benchmark puts this economy at a premium of 2.17 and at 0.750 for outsiders. The run is slightly kinder to outsiders, because a fifth of the insiders stay out and crowding makes the blocks dearer than at the floor.

The sale adds some inequality, because the insiders' gain goes to a fifth of the citizens. The Gini index rises from 0.276 for points to 0.337 for wealth, as panel (b) shows, and the richest 1 percent of the citizens hold 5.2 percent of all wealth against 3.4 percent of all points. Among the citizens who did not bid nothing changes, since each of them holds the same value per point.

\subsection{The Russian System on the Same Economy}\label{sec:russia-sim}

The benchmark for the design is the Russian system. We rebuild it from the rules of Section~\ref{sec:russia-rules} and run it on the same economy, with the same citizens and points, the same firms and the same investors. No market prices a firm under these rules. We therefore value what everyone ends with at the cash prices that the same investors pay in our round 1, as Section~\ref{sec:yardstick} set out. A point stands for a voucher, and its face value is the book value of all firms divided by all points.

Every firm is cut into 51 percent for its insiders, 29 percent for the voucher auction and 20 percent that the state keeps. Insiders hand in all their points at face value, which covers 23 percent of the formula price of their block. The rest was due in cash at a price that the record calls very low (Section~\ref{sec:failures}), and we count it as nothing. Of all points, a quarter is sold for cash, a quarter is placed with voucher funds, and the remaining 30 percent is bid by its holders, each in the auction of a single firm, where rule \eqref{eq:voucher} splits the block. A point sells for the value of a point placed with a fund divided by $\cv$, the price at which a citizen who values cash at $\cv$ is as well off selling as holding.

The system comes in two versions. \emph{As designed}, the points that citizens sell are bought by outside investors, who bid them in the auctions. \emph{As it turned out}, they are bought with company money, which we do not deduct from the value of the firms, and the shares go to the firm's own insiders (Section~\ref{sec:failures}). The rebuilt system can be set against the record on two counts. A point sells 60.5 percent below its face value, where vouchers traded 60 percent below theirs. In the version as it turned out, insiders hold 60 percent of the firms and citizens and voucher funds together 20 percent, where the record has 60 to 65 percent and about a fifth. Appendix~\ref{app:russia} gives the rules in full and says what comes from the record and what we had to assume.

\subsection{The Objectives, Scored}\label{sec:sim-score}

Table~\ref{tab:score} scores both systems on the seven objectives. Every measure is computed the same way for both, with the yardstick of Section~\ref{sec:yardstick}. A dagger marks what holds by rule under the design.

\begin{table}[!htb]
\centering
\caption{The seven objectives in the base economy: the design and the Russian system.}\label{tab:score}
\small
\begin{tabularx}{\linewidth}{@{}>{\raggedright\arraybackslash}p{1.22in}>{\raggedright\arraybackslash}Xrrr@{}}
\toprule
 & & & \multicolumn{2}{c}{The Russian system} \\
\cmidrule(l){4-5}
 & & The & as & as it \\
Objective & Measure & design & designed & turned out \\
\midrule
1. Market valuation & Firms priced before any point is spent & all\rlap{$^{\dagger}$} & none & none \\
\addlinespace[2pt]
2. Fair share & All citizens' value per point, $\bar r$ & 0.925\rlap{$^{\dagger}$} & 0.770 & 0.860 \\
 & Outsiders' value per point, $\rout$ & 0.765 & 0.325 & 0.325 \\
 & \quad lowest outsider & 0.765 & 0.213 & 0.213 \\
 & \quad highest outsider & 0.765 & 0.700 & 0.700 \\
 & Insiders' premium, $R$ & 2.05 & 7.89 & 9.28 \\
\addlinespace[2pt]
3. Cash at fair value & Cash for a point sold over its value & 1\rlap{$^{\dagger}$} & 0.241 & 0.241 \\
\addlinespace[2pt]
4. Revenue to & Cash raised (percent of $\sum_j \pz{j}$) & 30.0\rlap{$^{\dagger}$} & 6.0 & 6.0 \\
\phantom{4. }the state & \quad of which to the state & 7.5\rlap{$^{\dagger}$} & 0 & 0 \\
 & Shares that the state keeps (percent) & 0\rlap{$^{\dagger}$} & 20.0 & 20.0 \\
\addlinespace[2pt]
5. Insiders' claim & Insiders pay (percent of value received) & 43.2 & 9.4 & 9.4 \\
\addlinespace[2pt]
6. Limited & Insiders' stake in all firms (percent) & 24.9 & 51.0 & 60.0 \\
\phantom{6. }concentration & Gini index of wealth less that of points & 0.061 & 0.315 & 0.343 \\
 & Wealth of the richest 1 percent (percent) & 5.2 & 9.9 & 10.5 \\
\addlinespace[2pt]
7. Robustness to\newline\phantom{7. }manipulation & Cap on what a point buys when other bidders stay away (factor) & 1.45\rlap{$^{\dagger}$} & none & none \\
\bottomrule
\end{tabularx}
\end{table}

By rule, every firm is priced by investors before a point is spent, citizens as a group lose only the tax, a point sold fetches its full value, and the state receives a set share of the cash. All outsiders also fare alike. What the run adds is magnitudes. An outsider ends with 0.765 of the value of the points received, against 0.325 on average under the Russian system, where a single outsider ends with anything between 0.21 and 0.70. Insiders end with twice as much per point as outsiders under the design and with 7.9 to 9.3 times as much under the Russian system. The design's insiders pay 43 percent of the value they receive and end with a quarter of all firms, where Russian insiders pay 9 percent and end with 51 to 60 percent. The sale adds 0.06 to the Gini index of wealth, less than a fifth of what the Russian system adds.

The comparison does not depend on how cash is counted or on the unequal points (Appendix~\ref{app:results}). Changing the assumptions that we had to add to the record, one at a time, leaves the outsiders' value per point between 0.26 and 0.36 and the premium above 7 (Appendix~\ref{app:russia}). Two things do qualify it. Following the record, we count the cash part of the insiders' price as nothing, and insiders who paid it in full would have received no gift. And the Russian system sells insiders 51 percent of a firm and the design 25, a difference in size that Section~\ref{sec:insiders-share} separates from the rest of the rules.

\section{Robustness and the Role of Each Rule}\label{sec:robustness}

Section~\ref{sec:base} followed a single economy through both systems. This section asks two further questions. How much of that outcome was luck, and how far does it move when a size of the design, the behavior of insiders or the economy itself is different? And what is each rule of the design for? We answer the second by switching the rules off one at a time. Every case below is the base economy of Table~\ref{tab:settings} with one feature changed, or two where we say so, drawn twenty times. A draw replaces everything that is random, and unless we say otherwise a number is the mean over the twenty draws. In all, the design is run on 84 cases and the Russian system on 28 of them, and Appendix~\ref{app:results} has the tables behind this section. In every run the average of Proposition~\ref{prop:settlement} and the frontier \eqref{eq:frontier} hold to fifteen decimal places, which checks the simulation itself.

\subsection{Luck, Sizes and Behavior}\label{sec:luck}

Luck matters little. Over twenty draws of the base economy the outsiders' value per point lies between 0.764 and 0.768 under the design and between 0.324 and 0.325 under the Russian system, and the insiders' premium between 2.02 and 2.06 against 7.8 to 8.0. The sizes of the design matter as Section~\ref{sec:design} says they should. From an insiders' block of 10 percent, the no-gift block of this economy, to one of 35 percent the deal grows from 1.0 to 3.5, and outsiders move down the frontier of Figure~\ref{fig:theory} from 0.923 to 0.659, within 0.03 of the floor benchmark. The cash block and the lock work through the deal in the same way, and the tax moves the level for everyone.

\label{sec:others}The behavior that we assumed matters little as well. We change the turnout from 60 to 100 percent, the value of cash from one to five times its face value, and then both together. In every case outsiders end with between 0.755 and 0.806.  With the equilibrium crowding of each firm in place of the rule of thumb they end with 0.767 instead of 0.766. With other spreads of points, firm sizes and book values, and with other numbers of investors, firms and citizens, they stay between 0.764 and 0.767. Only the share of citizens who are insiders moves them (Section~\ref{sec:insiders-share}). Cash prices are another matter. All firms together sell at exactly their book value when one investor bids for each firm and at 1.81 times book value when eight bid on average, and the division of the value among citizens is the same. 

\subsection{What Each Rule Is For}\label{sec:rules}

We take four rules away, one at a time. Without the floor a block sells for whatever points are bid, as in the voucher auction \eqref{eq:voucher}. Every block then sells out, and at the base turnout little else changes. Outsiders end with 0.763 instead of 0.766. The floor earns its place when fewer insiders bid, which is the case of Section~\ref{sec:stayout-sim}.

Without the exchange nobody can add points. Each block sells at its floor and only as far as its insiders join, so a fifth of the shares on offer stays with the fund. Outsiders are slightly better off for it, at 0.79. The exchange is there for the insiders. It lets those who join take up the shares that absent colleagues leave, which is how the full design sells 98 percent of the shares on offer.

Without the lock insiders can bid 70 percent of every point instead of 50. The same block is then a deal of 1.79 instead of 2.50, and insiders pay 55 percent of the value they receive instead of 43. Outsiders gain from this as well and end with 0.799. What the lock buys does not show at cash prices. It keeps part of every insider's claim spread over all firms, and it lets a smaller block carry the same deal. Without a lock, a deal of 2.5 would take a block of 35 percent.

Without the payout citizens have no cash. Nobody can buy points, blocks sell as without the exchange, and the state keeps all of round 1's cash. Outsiders are left with their fund points and end with 0.565.

\subsection{Staying Out}\label{sec:stayout-sim}

\begin{figure}[!htb]
\centering
\includegraphics[width=\linewidth]{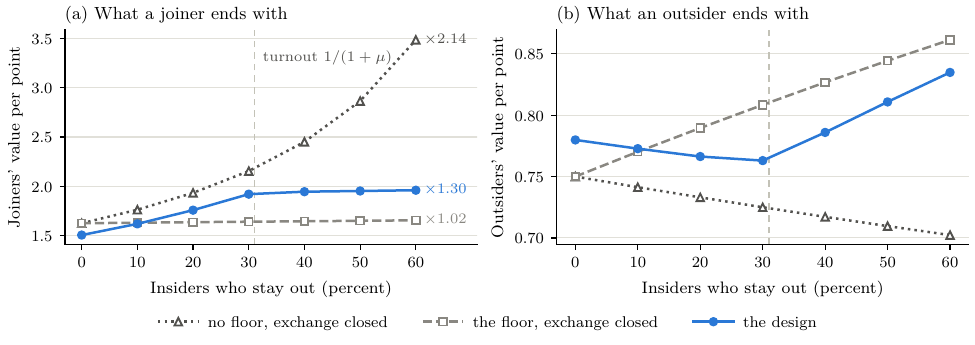}
\caption{What a joiner and an outsider end with as insiders stay out, under three sets of rules.}\label{fig:stayout}
\end{figure}

The seventh objective asks that keeping other bidders away should not pay, and Proposition~\ref{prop:floor} bounds what a point can buy. To measure what those who bid would gain if their colleagues stayed out, we lower the turnout $\eta$ by hand, from 100 to 40 percent, under three sets of rules: the proportional auction with no floor and no exchange, the floor without the exchange, and the full design (Figure~\ref{fig:stayout}). The test does not ask who would agree to stay out, only what there is to gain.

Without a floor the gain is large and keeps growing. When 60 percent of the insiders stay out, a joiner's value per point is 3.48 instead of 1.63, and the outsiders pay for it. Their value per point falls from 0.750 to 0.702. This is the weakness of the voucher auction (Section~\ref{sec:failures}) at work.

The floor removes the gain. The price cannot fall below the floor, so a joiner ends with 1.63 at full turnout and with 1.66 when 60 percent stay out. Every share that the absent insiders leave goes to the fund, and it is now the outsiders who gain from each absence.

The full design lies between the two, as the qualification to Proposition~\ref{prop:floor} said it would. At full turnout the blocks are crowded, and a joiner ends with 1.51. As colleagues stay out, the price falls back toward the floor and a joiner gains, up to 1.92 when 30 percent are absent. There the turnout is close to $1/(1+\mu)$, the dashed line in the figure, below which no block can sell out, and further absences bring a joiner almost nothing. At 60 percent a joiner's value per point is 1.30 times what it was at full turnout, within the factor of 1.45 that \eqref{eq:cap} allows. Outsiders lose a little up to the dashed line, from 0.780 to 0.763, and gain beyond it.
\subsection{The Share of Insiders}\label{sec:insiders-share}

\begin{figure}[!htb]
\centering
\includegraphics[width=\linewidth]{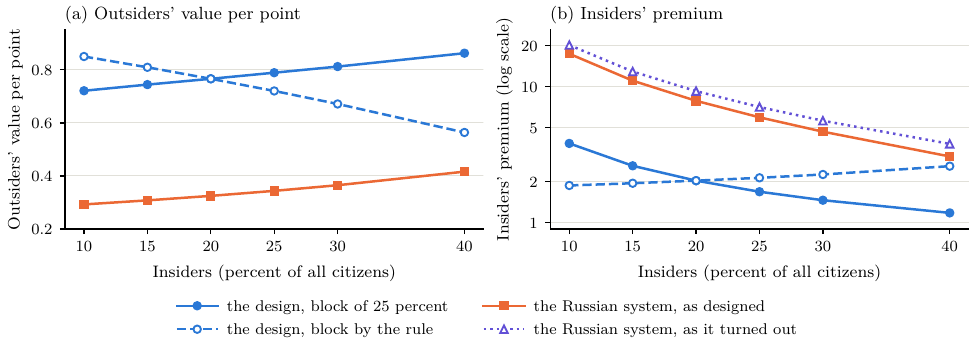}
\caption{The design and the Russian system by the share of citizens who are insiders.}\label{fig:russia}
\end{figure}

The share of citizens who are insiders, $\iota$, moves every result under both systems, and Figure~\ref{fig:russia} varies it from 10 to 40 percent. On average $\iota$ is also the insiders' share $\psi$ of all points.

Take the design first, with the insiders' block fixed at 25 percent. The fewer the insiders, the fewer points they pay for the same block. The deal is 5.0 where insiders are a tenth of the citizens and 1.25 where they are 40 percent, the premium runs from 3.8 down to 1.2, and outsiders end with 0.721 and with 0.863. A fixed block is thus a large gift to a few insiders and almost none to many. The block rule of Section~\ref{sec:deal} removes this arbitrariness. With $\delta = 2.5$ it gives a block of 12.5 percent for the smallest share of insiders and of 50 percent for the largest, and insiders then end with between 1.47 and 1.60 per point in every economy. The cost falls on the outsiders, whose value per point goes from 0.850 to 0.564, because the same gift goes to four times as many insiders.

The Russian block is 51 percent whatever the number of insiders, so its premium as designed runs from 17 down to 3.1, and its outsiders end with between 0.29 and 0.42. In all 28 cases run under both systems, on every draw, the design leaves outsiders with more than either version of the Russian system, gives insiders a smaller premium and ends with a lower Gini index of wealth.

How much of this gap is the size of the block, and how much is the rest of the rules? The two systems come closest where insiders are 40 percent of the citizens and the block rule gives them 50 percent of a firm. With blocks of equal size an outsider ends with 0.564 under the design and with 0.416 under the Russian system, 36 percent more. A block of 25 percent would leave outsiders 0.863 there, so two thirds of the distance from 0.863 to 0.416 is the size of the block. The remaining third is the rest of the design: insiders pay for their block at a price that their own bids set, cash goes to every citizen, and the state takes its part as a tax and not as a fifth of every firm. The smaller gift has a cost that the simulation cannot price. In the base economy insiders end with 1.56 per point under the design and with 2.55 under the Russian system as designed (Section~\ref{sec:limits}).

\section{Discussion}\label{sec:discussion}

What the design achieves is on record in Table~\ref{tab:score}. This section says what those results depend on and where they may not hold. It then explains why we dropped a third round, an auction in which all citizens would have bid points for shares.

\subsection{Limitations}\label{sec:limits}

The design covers only part of what the state has to sell. It is built for commercial firms that pass a size test, and the test is there for a reason. Round 1 needs several investors to bid for each firm, and round 2 needs so many insiders in a firm that one insider's bid hardly moves its price. Neither holds for a shop. Where the line is drawn also decides how many citizens are insiders, the one feature of the economy that moves every outcome (Section~\ref{sec:insiders-share}). Four citizens in five are outsiders in the base economy, but any of them may be an insider of some firm that is privatized by another route. Our measure of a fair share does not see what they receive there.

Inside the sale, every result is measured at cash prices and so depends on round 1. Proposition~\ref{prop:dominant} assumes private values, and its dominant strategy is lost if an investor's value depends on what rivals know about the firm. The larger concern is how many investors come. The design needs two for a price that means something, and the base economy supplies them, none short of cash, for all firms at once. Private capital is scarce, and many firms may draw a single bidder, who pays the reserve. Investors who agree beforehand not to bid against each other pay no more. Our measures are ratios to cash prices and do not register the loss. With one investor per firm, citizens and the state receive little more than half the cash that they receive with eight on average, and the outsiders' value per point differs only in the third decimal (Section~\ref{sec:others}). An auction with one more bidder raises more on average than the best-designed sale without that bidder \cite{bulowklemperer1996}, so the effort belongs in bringing investors to the sale. The state and every citizen, insiders included, have a stake in it, since each higher bid raises the tax and the payout.

Round 2 is simulated and not solved. The theory leaves open who joins and what crowding insiders expect, and Section~\ref{sec:sim-economy} fills the gap with three assumptions. Changing them moves the outsiders little (Section~\ref{sec:others}), but behavior of another kind is not covered. We set the turnout in every case, so the simulation cannot say how many insiders a given deal draws in. That is the question behind their consent. Insiders are given a stake because they can stop a privatization, and we cannot show that the design's smaller gift would have been enough for them (Section~\ref{sec:insiders-share}). The deal is the lever for it. All joiners of a firm expect the same crowding, and nothing says where such a guess comes from, since the forms are sealed and the auction runs once. Valuations are drawn one insider at a time, although colleagues see the same firm. Shared views would make them buy together or not at all, and the crowding harder to guess than in our runs. Publishing each firm's turnout before the forms are due would remove one of the two unknowns. How well real insiders guess is a question for the laboratory, where the proportional auction has been studied \cite{baekagel2022}.

The paper stops at the settlement. The fund then holds 45 percent of every firm or more, and in the base economy two thirds of what an outsider ends with is fund points, which we value at cash prices (Assumption~\ref{ass:oneprice}). The model does not say when the fund sells its shares, at what prices or under whose control. That part of the outsiders' value per point is therefore a claim and not cash. If the fund's shares later sell 10 percent below their cash prices, the outsiders' value per point falls by 0.05. The comparison with the Russian system depends less on this. Its outsiders end with less cash and with less in shares and fund claims, so they stay behind at any discount that applies to both systems. \citet{demouginsinn1994} study a sale in which the state keeps a silent share of the firm and show that it can raise more than a sale of the whole firm for cash. The fund holds such a share, and a model of how it is later sold is what our valuation lacks most.

\subsection{The Third Round We Dropped}\label{sec:tried}

An earlier version of the design had a third round. After round 2 a quarter of every firm was to be sold to all citizens for points, in one sealed proportional auction. A citizen could place points on a firm. By default, points not placed were spread over all firms in proportion to cash prices. We wrote the rules in full and then took the round out, and its quarter is now part of the fund block.

Such a round has nothing left to do. Round 1 has priced every firm, and the blocks on offer are the same whatever is bid, so at cash prices the round can only move value from one citizen to another. By our own account outsiders cannot judge a firm accurately (Section~\ref{sec:participants}). If nobody bids, all hold the default, and the round is the fund under another name. If some bid on firms they have heard of, those firms draw more points than their value calls for, and with sealed forms nobody sees it coming. A point placed on such a firm buys less than a point buys on average, and the difference goes to those whose points went elsewhere. The voucher auctions of the Russian system are such a round, and there what a point brings depends on the firm it is bid for (Table~\ref{tab:score}). Without a third round, every citizen who does not bid ends with the same value per point (Proposition~\ref{prop:settlement}).

The choice has a price. The fund holds 45 percent of every firm where it could have held as little as 20, which adds weight to what we do not model, and a citizen who knows a firm cannot act on it. Where many citizens hold informed views, the round would have a purpose again.
\section{Conclusion}\label{sec:conclusion}

We asked by what rules state firms should pass to private owners when citizens have almost no money and no market has ever priced a firm. Our answer is one mechanism for the whole sale. An ascending clock auction prices every firm with investors' cash before a point is spent, and citizens receive most of that cash. A proportional auction with a floor sells insiders a block of their own firm, and a fund holds the rest for all citizens. We proved that truthful bidding is dominant for investors, the floor caps what insiders gain when colleagues stay away, every citizen who does not bid ends with the same value per point, and citizens as a group lose only the tax.

We tested the design by simulation, and it performs well on all seven objectives. Outsiders keep 77 percent of the value of their points, against 32 percent under the Russian system, and the design does better on every other objective. Much of this gap comes from the design's smaller block for insiders, but when both systems give insiders a block of equal size, outsiders still keep about a third more. These results are robust to luck and to the behavior we assume for insiders. The one political judgment the design cannot avoid is the size of the insiders' block, which sets how much they receive. Whatever they gain above the average, the other citizens pay, and an accounting identity states the terms. The broader lesson is that when investors bid first and in hard currency, every later step can be tied by rule to the price they pay, and no citizen bids for a firm that nobody has priced.

\clearpage
\appendix
\counterwithin*{table}{section}
\renewcommand{\thetable}{\thesection\arabic{table}}
\counterwithin*{equation}{section}
\renewcommand{\theequation}{\thesection\arabic{equation}}
\renewcommand{\theHequation}{\thesection.\arabic{equation}}
\newcommand{\restatedhead}{}
\theoremstyle{plain}
\newtheorem*{restatedprop}{\restatedhead}
\newenvironment{restated}[2]{\renewcommand{\restatedhead}{Proposition~\ref{#1}}\begin{restatedprop}[#2]}{\end{restatedprop}}

\noindent{\LARGE\bfseries Appendix}\par\medskip

\section{Proofs}\label{app:proofs}

This appendix proves the four propositions of Section~\ref{sec:design} and the claims that the section makes in its text without a proposition, among them that round 2 has no dominant strategy. It then works out the floor benchmark of Section~\ref{sec:frontier} and proves the result on the equilibrium crowding that Section~\ref{sec:sim-equilibrium} uses. Each proposition is stated again before its proof, and a formula of the main text keeps the number it has there.

\subsection*{Proof of Proposition~\ref{prop:dominant}}

\begin{restated}{prop:dominant}{Truthful bidding}
In the ascending clock auction, staying in until the price reaches one's own value and leaving at that price is a dominant strategy: whatever the rivals do, no other plan earns more. When all investors bid this way, the one with the highest value wins the cash block of firm $j$ and pays the second-highest value, or the reserve $aK_j$ if no other investor bids. The cash price is then at least the book value, $\pz{j} \ge K_j$.
\end{restated}

\noindent\emph{Proof.} Take one investor in the auction for the cash block of firm $j$, and let $v$ be the investor's value for the block. By the rules of Section~\ref{sec:round1} the price opens at the reserve $aK_j$ and only rises. An investor who leaves earns nothing. The last investor left wins the block and pays the price $p$ at which the last rival left, or the reserve if there is no rival, and so earns $v - p$. We compare leaving at the price $v$ with any other plan, for any behavior of the rivals.
\begin{enumerate}[leftmargin=2.2em,itemsep=1pt,topsep=3pt]
  \item \emph{Leaving earlier.} Suppose the investor leaves at a price $\ell < v$ instead. Up to $\ell$ the two plans are the same. If a rival is still in at that price, leaving earns nothing, while staying in until $v$ earns either nothing or $v - p \ge 0$ at some price $p \le v$. If the last rival leaves exactly at $\ell$, an investor who leaves as well wins only by lot, while an investor who stays in wins for certain, in both cases at the price $\ell$. Leaving earlier therefore never earns more.
  \item \emph{Staying longer.} Suppose the investor stays in above $v$ instead. Up to $v$ the two plans are the same, and if the investor has won by then, both earn the same. If a rival is still in at $v$, the investor can win only at a price $p \ge v$, which earns $v - p \le 0$, while leaving at $v$ earns nothing. Staying longer therefore never earns more.
  \item \emph{Dominance.} Steps 1 and 2 hold whatever the rivals do, so leaving at one's own value is a dominant strategy.
  \item \emph{The outcome.} When all investors bid this way, each of them leaves when the price reaches their value, so they leave in the order of their values. The last one left has the highest value and pays the price at which the last rival left, which is the second-highest value. A lone investor pays the reserve. No investor values the block below its share of the book value, $aK_j$ (Section~\ref{sec:participants}), so in both cases the winner pays $P_j \ge aK_j$. The cash price of the firm is this payment scaled up to the whole firm, $\pz{j} = P_j / a$ \eqref{eq:cashprice}, and therefore $\pz{j} \ge aK_j / a = K_j$. \qed
\end{enumerate}

\subsection*{Proof of Proposition~\ref{prop:floor}}

\begin{restated}{prop:floor}{The floor}
Whatever the insiders of firm $j$ bid, they together receive
\begin{equation*}
  X_j \;=\; \sum_{i \in \Ins{j}} x_i \;=\; w \min\Big\{1,\ \frac{D_j}{\VU{j}}\Big\} \;\le\; w \tag{\ref{eq:sold}}
\end{equation*}
of the firm, and one point bid buys
\begin{equation*}
  \frac{w}{(1+\mu)\,\VU{j}} \;\le\; \frac{x_i}{b_i} \;\le\; \frac{w}{\VU{j}} \tag{\ref{eq:cap}}
\end{equation*}
of it. Without the floor a point would buy $w / D_j$, which grows without bound as the bids fall. With the other bids held fixed, the share of an insider never falls when the insider bids more points.
\end{restated}

\noindent\emph{Proof.} Insider $i$ of firm $j$ bids $b_i$ points, and all bids for the firm add up to $D_j$. The floor is the number of usable points that all insiders of the firm hold, $\VU{j} = \sum_{i \in \Ins{j}} \BU{i}$ \eqref{eq:floor}. Rule 4 of Section~\ref{sec:round2} sets the price of the whole firm in points, $\pi_j = \max\{\VU{j},\ D_j\} / w$ \eqref{eq:price}, and the share of each bidder, $x_i = b_i / \pi_j$ \eqref{eq:share}. Putting the price into the share gives the formula on which the whole proof rests,
\begin{equation}\label{eq:ownshare}
  x_i \;=\; \frac{w\,b_i}{\max\{\VU{j},\ D_j\}} .
\end{equation}
\begin{enumerate}[leftmargin=2.2em,itemsep=1pt,topsep=3pt]
  \item \emph{The block.} Adding \eqref{eq:ownshare} over the insiders of the firm, whose bids add up to $D_j$, gives $X_j = w\,D_j / \max\{\VU{j},\ D_j\}$. While the bids are below the floor, the larger of the two numbers is $\VU{j}$ and the fraction is $D_j / \VU{j}$. Once they reach it, the larger number is $D_j$ and the fraction is one. In both cases this is \eqref{eq:sold}.
  \item \emph{What a point buys.} Dividing \eqref{eq:ownshare} by $b_i$ gives $x_i / b_i = w / \max\{\VU{j},\ D_j\}$. The larger number is never below $\VU{j}$, which gives the upper bound in \eqref{eq:cap}. For the lower bound, an insider can bid no more than the usable points and the points bought with the payout, $b_i \le (1+\mu)\,\BU{i}$ by rule 3 and \eqref{eq:mu}. Adding this over the insiders of the firm gives $D_j \le (1+\mu)\,\VU{j}$, so the larger number is never above $(1+\mu)\,\VU{j}$.
  \item \emph{Without the floor.} The block would then sell for the points bid alone. The firm would cost $D_j / w$ points and one point would buy $w / D_j$, which grows without bound as $D_j$ falls toward zero.
  \item \emph{Bidding more never brings less.} Fix the points $D_{-i} = D_j - b_i$ that the other insiders of the firm bid. By \eqref{eq:ownshare} the share of insider $i$ depends on the insider's own bid as
  \begin{equation}\label{eq:shareofbid}
    x_i(b_i) \;=\; \frac{w\,b_i}{\max\{\VU{j},\ b_i + D_{-i}\}} .
  \end{equation}
  While $b_i + D_{-i} \le \VU{j}$, this is $w\,b_i / \VU{j}$, which rises with $b_i$. When $b_i + D_{-i} > \VU{j}$, it is $w\,b_i / (b_i + D_{-i}) = w - w\,D_{-i} / (b_i + D_{-i})$, which does not fall as $b_i$ rises. The two expressions agree where $b_i + D_{-i} = \VU{j}$, so the share never falls. \qed
\end{enumerate}

\subsection*{The absence of a dominant strategy in round 2}

Section~\ref{sec:deal} says that round 2, unlike round 1, has no dominant strategy. In round 2 all bids together set the price of the block, so what the points of one insider buy depends on what the colleagues bid. We show what this does to a joiner's choice between bidding the usable points alone and buying points as well.

Take a joiner $i$ of firm $j$, and let $D_{-i}$ be the points that the other insiders of the firm bid. We assume that $(1+\mu)\,\BU{i} \le \VU{j}$, which leaves out only an insider who alone holds most of the usable points of the firm. Buying raises the joiner's bid from $\BU{i}$ to $(1+\mu)\,\BU{i}$ and costs the whole payout, which is $m_0 B_i = \mu\,\BU{i}\,\qs$ by \eqref{eq:mu}. The joiner values a share of the firm at $\theta_i$ times its cash price and a unit of cash at $\cv$ (Section~\ref{sec:participants}). With the share $x_i(\cdot)$ of \eqref{eq:shareofbid}, the gain from buying is
\begin{equation}\label{eq:gainexact}
  G_i \;=\; \theta_i\,\pz{j}\,\Big[x_i\big((1+\mu)\,\BU{i}\big) - x_i\big(\BU{i}\big)\Big] \;-\; \cv\,\mu\,\BU{i}\,\qs .
\end{equation}
The first term is what the extra shares are worth to the joiner, and the second is the worth of the cash paid for them. If the crowding is $k$ with and without the purchase, each of the $\mu\,\BU{i}$ bought points buys $w / (k\,\VU{j})$ of the firm. With the deal $\delta_j = w\,\pz{j} / (\VU{j}\,\qs)$ of \eqref{eq:deal}, the gain \eqref{eq:gainexact} is then
\begin{equation}\label{eq:gain}
  G_i \;=\; \mu\,\BU{i}\,\qs\,\Big(\frac{\theta_i\,\delta_j}{k} - \cv\Big) \;=\; \mu\,\BU{i}\,\cv\,\qs\,\Big(\frac{\rho_i}{k} - 1\Big) ,
  \qquad \rho_i \;=\; \frac{\theta_i\,\delta_j}{\cv} .
\end{equation}
This is the comparison of Section~\ref{sec:deal}, which treats one insider as small next to the firm. Buying pays when $k \le \rho_i$, so $\rho_i$ is the highest crowding at which joiner $i$ still gains from buying. We call it the joiner's \emph{break-even crowding}. The two cases that follow use \eqref{eq:gainexact} itself, so the joiner's own weight in the firm is counted in full.
\begin{enumerate}[leftmargin=2.2em,itemsep=1pt,topsep=3pt]
  \item \emph{Few colleagues bid.} Suppose the colleagues bid so little that the block stays at its floor even with the joiner's purchase, $D_{-i} + (1+\mu)\,\BU{i} \le \VU{j}$, as it does when all of them stay out. Both bids are then paid for at the floor, $x_i(b) = w\,b / \VU{j}$, and \eqref{eq:gainexact} is \eqref{eq:gain} at a crowding of one, $G_i = \mu\,\BU{i}\,\cv\,\qs\,(\rho_i - 1)$. Buying earns more than not buying whenever $\rho_i > 1$.
  \item \emph{All colleagues join and buy.} Then $D_{-i} = (1+\mu)\,(\VU{j} - \BU{i})$, and the block is crowded with or without the joiner's purchase. Without it all bids come to $(1+\mu)\,\VU{j} - \mu\,\BU{i}$, and with it to $(1+\mu)\,\VU{j}$. By \eqref{eq:shareofbid} the joiner receives $w\,\BU{i} / \big((1+\mu)\,\VU{j} - \mu\,\BU{i}\big)$ of the firm without the purchase and $w\,\BU{i} / \VU{j}$ with it, and \eqref{eq:gainexact} becomes
  \begin{equation}\label{eq:gainhigh}
    G_i \;=\; \mu\,\BU{i}\,\cv\,\qs\,\bigg(\rho_i\,\frac{\VU{j} - \BU{i}}{(1+\mu)\,\VU{j} - \mu\,\BU{i}} - 1\bigg) \;<\; \mu\,\BU{i}\,\cv\,\qs\,\Big(\frac{\rho_i}{1+\mu} - 1\Big) .
  \end{equation}
  The inequality in \eqref{eq:gainhigh} holds because $(1+\mu)\,(\VU{j} - \BU{i})$ is smaller than $(1+\mu)\,\VU{j} - \mu\,\BU{i}$. Buying earns less than not buying whenever $\rho_i \le 1+\mu$.
  \item \emph{No bid is best in both cases.} For every joiner with $1 < \rho_i \le 1+\mu$, buying is the better bid in the first case and the worse one in the second. Neither bid is best whatever the colleagues do, so such a joiner has no dominant strategy and has to guess the crowding. At the base sizes the range runs from 1 to 1.45.
\end{enumerate}
As in Section~\ref{sec:deal}, the gain leaves out that a buyer, unlike the other joiners, sells no points at the settlement. What that is worth depends on $f$ and $h$, which are again decided by what all others bid.

\subsection*{Proof of Proposition~\ref{prop:settlement}}

\begin{restated}{prop:settlement}{The settlement}
Whatever anyone bids, (i) every citizen who bids nothing ends with the same value per point,
\begin{equation*}
  r_i \;=\; (1-\tx)\,a \;+\; (1-a)\Big[f + (1-f)\,\frac{h}{\qs}\Big] , \tag{\ref{eq:nonbidder}}
\end{equation*}
and (ii) all citizens together end with $\bar r = 1 - \tx\,a$ of the value of their points.
\end{restated}

\noindent\emph{Proof.} In the settlement of Section~\ref{sec:settlement} citizen $i$ has bought $e_i$ points and holds $u^0_i$ points when round 2 closes. Everyone who bought no points is a seller and gives up the same share $f$ of these points for $\qs$ in cash each. Afterwards the citizen holds $u_i$ fund points, each worth $h$, and $m_i$ in cash,
\begin{align*}
  f &\;=\; \frac{\sum_i e_i}{\sum_{i:\,e_i = 0} u^0_i} , \tag{\ref{eq:f}}\\[3pt]
  (u_i,\ m_i) &\;=\;
  \begin{cases}
    \big((1-f)\,u^0_i,\ \ m_0 B_i + f\,\qs\,u^0_i\big) & \text{for a seller,} \\[3pt]
    \big(u^0_i,\ \ 0\big) & \text{for a buyer,}
  \end{cases} \tag{\ref{eq:after}}\\[3pt]
  h &\;=\; \frac{\sum_j (1 - a - X_j)\,\pz{j}}{\sum_i u_i} . \tag{\ref{eq:h}}
\end{align*}
A citizen who did not bid still holds the locked and the usable points, $u^0_i = (1-a)\,B_i$. A joiner has bid every usable point, $\BU{i} = (1-a-\phi)\,B_i$ \eqref{eq:usable}, and holds only the locked ones, $u^0_i = \phi B_i$. The wealth of citizen $i$ is $y_i = m_i + x_i\,\pz{j(i)} + u_i\,h$, the cash, the shares of the citizen's own firm at its cash price and the fund points. The value per point is $r_i = y_i / (\qs B_i)$ \eqref{eq:rpoint}, and the payout per point is $m_0 = (1-\tx)\,a\,\qs$ \eqref{eq:payout}.

\medskip\noindent\emph{Part (i).}
\begin{enumerate}[leftmargin=2.2em,itemsep=1pt,topsep=3pt,beginpenalty=10000]
  \item A citizen who bids nothing buys no points and is therefore a seller, with $u^0_i = (1-a)\,B_i$ and with no shares, $x_i = 0$. By \eqref{eq:after} this citizen ends with the wealth
  \begin{equation}\label{eq:nonbidwealth}
    y_i \;=\; \underbrace{m_0 B_i}_{\text{the payout}} \;+\; \underbrace{f\,\qs\,(1-a)\,B_i}_{\text{cash for the points sold}} \;+\; \underbrace{(1-f)(1-a)\,B_i\,h}_{\text{the fund points kept}} .
  \end{equation}
  \item Dividing \eqref{eq:nonbidwealth} by $\qs B_i$ and putting in $m_0 = (1-\tx)\,a\,\qs$ gives \eqref{eq:nonbidder}. The citizen's points $B_i$ have dropped out, and $f$, $h$ and $\qs$ are the same for everyone. All citizens who bid nothing therefore end with the same value per point, an outsider and an insider who stayed out alike.
  \item \emph{The equal share is needed.} Suppose instead that each seller gave up a share $f_i$ of their own. Steps 1 and 2 then give $r_i = (1-\tx)\,a + (1-a)\big[f_i + (1-f_i)\,h/\qs\big]$, and for two citizens $i$ and $k$ who bid nothing
  \begin{equation}\label{eq:unequal}
    r_i - r_k \;=\; (1-a)\,(f_i - f_k)\Big(1 - \frac{h}{\qs}\Big) .
  \end{equation}
  A point sold brings $\qs$ and a point kept is worth $h$, so by \eqref{eq:unequal} whoever sells more ends with more when $h < \qs$. Since $a < 1$, the difference is zero for $h \ne \qs$ only if $f_i = f_k$.
\end{enumerate}

\medskip\noindent\emph{Part (ii).}
\begin{enumerate}[leftmargin=2.2em,itemsep=1pt,topsep=3pt,beginpenalty=10000]
  \item \emph{Cash.} By \eqref{eq:after} a buyer ends with no cash and a seller with $m_0 B_i + f\,\qs\,u^0_i$. By the definition \eqref{eq:f} of $f$ the sellers give up exactly the points bought, $f \sum_{\text{sellers}} u^0_i = \sum_i e_i$. Each buyer spent the whole payout on points, $\qs\,e_i = m_0 B_i$ by \eqref{eq:mu}. All citizens together therefore hold
  \begin{equation}\label{eq:allcash}
    \begin{aligned}
    \sum_i m_i &\;=\; \sum_{\text{sellers}} m_0 B_i \;+\; \qs \sum_i e_i \;=\; \sum_{\text{sellers}} m_0 B_i \;+\; \sum_{\text{buyers}} m_0 B_i \\
               &\;=\; m_0 V \;=\; (1-\tx) \sum_j P_j .
    \end{aligned}
  \end{equation}
  The settlement only moves cash from one citizen to another, and the total stays what round 1 paid out \eqref{eq:payout}.
  \item \emph{Shares and fund points.} The insiders of firm $j$ hold the part $X_j$ of it, and the fund holds the part $1 - a - X_j$. By \eqref{eq:h} all fund points together are worth what the fund holds, $h \sum_i u_i = \sum_j (1 - a - X_j)\,\pz{j}$, so that
  \begin{equation}\label{eq:allshares}
    \sum_j X_j\,\pz{j} \;+\; h \sum_i u_i \;=\; (1-a) \sum_j \pz{j} ,
  \end{equation}
  whatever the insiders bid.
  \item \emph{All citizens.} The wealth of all citizens is the sum of \eqref{eq:allcash} and \eqref{eq:allshares}. With $\sum_j P_j = a \sum_j \pz{j}$ by \eqref{eq:cashprice} and $\sum_j \pz{j} = \qs V$ by \eqref{eq:qstar}, it is $(1-\tx)\,a\,\qs V + (1-a)\,\qs V = (1 - \tx\,a)\,\qs V$. Dividing by the value of all points, $\qs V$, gives $\bar r = 1 - \tx\,a$. \qed
\end{enumerate}

\medskip\noindent\emph{The fund carries the insiders' discount.} Section~\ref{sec:settlement} states this after Proposition~\ref{prop:settlement}.
\begin{enumerate}[leftmargin=2.2em,itemsep=1pt,topsep=3pt,beginpenalty=10000]
  \item \emph{The fund points.} When round 2 opens, citizens hold the locked and the usable points, $(1-a)\,V$ in all. A point leaves its holder only by being bid in round 2. The joiners bid their usable points directly. The points bought are bid as well, and the sellers give up exactly as many as were bought. The points still held after the settlement are the fund points, so
  \begin{equation}\label{eq:fundpoints}
    \sum_i u_i \;=\; (1-a)\,V \;-\; \sum_j D_j .
  \end{equation}
  \item \emph{The discount.} Write $\Delta = \sum_j X_j\,\pz{j} - \qs \sum_j D_j$ for the value of the shares that insiders receive less the value of the points that they pay. By \eqref{eq:allshares}, with $\sum_j \pz{j} = \qs V$, and then by \eqref{eq:fundpoints},
  \begin{equation}\label{eq:fundworth}
    h \sum_i u_i \;=\; (1-a)\,\qs V - \sum_j X_j\,\pz{j} \;=\; \qs \sum_i u_i - \Delta ,
    \qquad\text{so that}\qquad
    h \;=\; \qs - \frac{\Delta}{\sum_i u_i} .
  \end{equation}
  If insiders paid the full value of their shares, $\Delta$ would be zero, and by \eqref{eq:fundworth} a fund point would be worth a whole point. Each unit of $\Delta$ lowers the worth of the fund by one unit, spread evenly over all fund points, and $h$ lies below $\qs$ whenever insiders buy at a discount.
\end{enumerate}

\medskip\noindent\emph{The sellers can cover the buyers.} The settlement needs $f \le 1$, and Section~\ref{sec:settlement} says when that is certain.
\begin{enumerate}[leftmargin=2.2em,itemsep=1pt,topsep=3pt,beginpenalty=10000]
  \item A buyer buys $e_i = (1-\tx)\,a\,B_i$ points by \eqref{eq:mu}. All buyers are insiders, and all insiders together hold $\psi V$ points, so $\sum_i e_i \le (1-\tx)\,a\,\psi V$.
  \item Every outsider is a seller and holds $(1-a)\,B_i$ points, so the sellers hold at least $(1-a)(1-\psi)\,V$ points.
  \item Dividing the first bound by the second, as \eqref{eq:f} divides the points bought by the points of the sellers, gives
  \begin{equation}\label{eq:fbound}
    f \;\le\; \frac{(1-\tx)\,a\,\psi}{(1 - a)(1 - \psi)} .
  \end{equation}
  The right-hand side of \eqref{eq:fbound} is at most one when $\psi\,(1 - \tx\,a) \le 1 - a$. At the base sizes that is $\psi \le 0.70 / 0.925$, or about 0.76. In the base economy of Section~\ref{sec:base} the bound on $f$ is 8.0 percent.
\end{enumerate}

\subsection*{Proof of Proposition~\ref{prop:frontier}}

\begin{restated}{prop:frontier}{The frontier}
For any outcome that is valued with the yardstick of Section~\ref{sec:yardstick}, $\bar r = \psi\,\rins + (1-\psi)\,\rout$, and therefore, with the insiders' premium $R$,
\begin{equation*}
  \rout \;=\; \frac{\bar r}{1 + \psi\,(R - 1)} . \tag{\ref{eq:frontier}}
\end{equation*}
\end{restated}

\noindent\emph{Proof.} The value per point of a group is its wealth divided by the value of its points (Section~\ref{sec:yardstick}), so the wealth of a group is its value per point times $\qs$ times its points. Insiders hold $\psi V$ points and outsiders $(1-\psi)\,V$. Every citizen is one or the other, so the wealth of the two groups adds up to the wealth of all citizens, $\bar r\,\qs V = \rins\,\qs\,\psi V + \rout\,\qs\,(1-\psi)\,V$. Dividing by $\qs V$ gives $\bar r = \psi\,\rins + (1-\psi)\,\rout$. The premium is $R = \rins / \rout$, and with $\rins = R\,\rout$ this is $\bar r = \rout\,[1 + \psi\,(R-1)]$. Dividing by the bracket, which is positive, gives \eqref{eq:frontier}. \qed

\subsection*{The floor benchmark}

Section~\ref{sec:frontier} marks the floor benchmark on the frontier. In it every insider joins and nobody buys points, so every insider bids exactly the usable points and $D_j = \VU{j}$ in every firm. The crowding $k_j = \max\{1,\ D_j / \VU{j}\}$ \eqref{eq:crowding} is then one, and every block is sold in full, $X_j = w \min\{1,\ D_j / \VU{j}\} = w$ \eqref{eq:sold}. No points are bought, so the share $f$ that the sellers give up is zero by \eqref{eq:f}, and nobody sells.
\begin{enumerate}[leftmargin=2.2em,itemsep=1pt,topsep=3pt]
  \item \emph{The fund points.} An outsider holds $(1-a)\,B_i$ points and an insider, who bid every usable point, holds $\phi B_i$. Outsiders received $(1-\psi)\,V$ points and insiders $\psi V$, so with the no-gift block $\wn = (1 - a - \phi)\,\psi$ of \eqref{eq:nogift},
  \begin{equation}\label{eq:benchpoints}
    \sum_i u_i \;=\; (1-a)(1-\psi)\,V + \phi\,\psi V \;=\; (1-a)\,V - (1 - a - \phi)\,\psi V \;=\; (1 - a - \wn)\,V .
  \end{equation}
  \item \emph{A fund point.} The fund holds the part $1 - a - w$ of every firm, which at cash prices is worth $(1 - a - w)\,\qs V$ by \eqref{eq:qstar}. By \eqref{eq:h} a fund point is worth this divided by the fund points \eqref{eq:benchpoints}. In units of the value of a point,
  \begin{equation}\label{eq:benchfund}
    \frac{h}{\qs} \;=\; \frac{1 - a - w}{1 - a - \wn} .
  \end{equation}
  \item \emph{The two groups.} For every point received an outsider has the payout and $1 - a$ fund points, which is \eqref{eq:nonbidder} with $f = 0$. The insiders as a group have the payout, their blocks, which are worth $w\,\qs V$ and are spread over $\psi V$ points, and $\phi$ fund points for every point received. Dividing by $\qs$,
  \begin{align}
    \rout &\;=\; (1-\tx)\,a \;+\; (1 - a)\,\frac{h}{\qs} , \label{eq:benchout}\\[3pt]
    \rins &\;=\; (1-\tx)\,a \;+\; \frac{w}{\psi} \;+\; \phi\,\frac{h}{\qs} . \label{eq:benchins}
  \end{align}
  \item \emph{The numbers.} At the no-gift block, $w = \wn$, a fund point is worth a full point by \eqref{eq:benchfund}, and \eqref{eq:benchout} and \eqref{eq:benchins} both give $1 - \tx\,a$, because $\wn / \psi = 1 - a - \phi$. At the base sizes and with $\psi = 0.2$ the no-gift block is 10 percent. A block of 25 percent then gives $h / \qs = 0.45 / 0.60 = 0.75$, $\rout = 0.750$ and $\rins = 1.625$, the square in Figure~\ref{fig:theory}.
\end{enumerate}

\subsection*{The equilibrium crowding}

Section~\ref{sec:sim-equilibrium} fixes the insiders who join in firm $j$ and their valuations, and asks what they bid when all of them expect the same crowding $k$. By the bid rule \eqref{eq:bid} a joiner bids the usable points $\BU{i}$ and buys $\mu\,\BU{i}$ more when $\theta_i\,\delta_j / k \ge \cv$, that is, when $k$ is no larger than the joiner's break-even crowding $\rho_i = \theta_i\,\delta_j / \cv$ of \eqref{eq:gain}. The points bid, and the crowding \eqref{eq:crowding} that they produce, are therefore
\begin{equation}\label{eq:bidsatk}
  D_j(k) \;=\; \sum_{\text{joiners}} \BU{i} \;+\; \mu \sum_{\text{joiners with } \rho_i \ge k} \BU{i} ,
  \qquad
  C_j(k) \;=\; \max\Big\{1,\ \frac{D_j(k)}{\VU{j}}\Big\} .
\end{equation}

\begin{proposition}[Equilibrium crowding]\label{prop:equilibrium}
There is a largest crowding $k^*_j \ge 1$ such that the bids placed in expectation of it produce at least that crowding, $\max\{1,\ D_j(k^*_j)/\VU{j}\} \ge k^*_j$. If all joiners of the firm expect less than $k^*_j$, the block ends more crowded than they expected, and if they expect more, it ends less crowded.
\end{proposition}

\noindent\emph{Proof.} Drawn against $k$, the crowding $C_j(k)$ is a staircase that only steps down, and $k^*_j$ is the last point at which it is still on or above the line where the crowding produced equals the crowding expected.
\begin{enumerate}[leftmargin=2.2em,itemsep=1pt,topsep=3pt]
  \item \emph{The bids never rise with $k$.} As $k$ rises, joiners only leave the group of buyers in \eqref{eq:bidsatk}, so $D_j(k)$ and $C_j(k)$ never rise. A joiner with $\rho_i = k$ still buys. Hence $C_j$ does not change just below any $k$: $C_j(k') = C_j(k)$ for every $k' < k$ that is close enough to $k$.
  \item \emph{The crowdings that the bids reach.} Let $S$ be the set of all $k \ge 1$ with $C_j(k) \ge k$. It contains $k = 1$, because $C_j$ is never below one. It contains no $k$ above $1 + \mu$, because the bids never exceed $(1+\mu)\,\VU{j}$ (step 2 of the proof of Proposition~\ref{prop:floor}). Let $k^*_j$ be its least upper bound.
  \item \emph{Below a member of $S$.} If $k$ is in $S$ and $1 \le k' < k$, then $C_j(k') \ge C_j(k) \ge k > k'$ by step 1. Every crowding below a member of $S$ is therefore in $S$ as well, and the bids placed for it produce more crowding than expected.
  \item \emph{The largest member.} By step 3 every $k' < k^*_j$ is in $S$. For $k'$ close enough to $k^*_j$, step 1 gives $C_j(k^*_j) = C_j(k') \ge k'$, and letting $k'$ approach $k^*_j$ gives $C_j(k^*_j) \ge k^*_j$. So $k^*_j$ is in $S$ and is its largest member. If $k^*_j = 1$ this holds at once.
  \item \emph{Above it.} No $k > k^*_j$ is in $S$, so the bids placed for such a $k$ produce $C_j(k) < k$, less crowding than expected. With step 3 this proves the proposition. \qed
\end{enumerate}

At $k^*_j$ the block ends as crowded as the joiners expected, up to the points of the joiners with $\rho_i = k^*_j$, as a rule a single one. The equilibrium crowding depends on the valuations of all joiners, which nobody observes. The next result places it between the crowding that the joiners expected and the crowding that their bids then produced.

\begin{corollary}[A bound on the distance from equilibrium]\label{cor:distance}
Let all joiners of firm $j$ expect a crowding $\kh$ between 1 and $1+\mu$, and let $k_j = C_j(\kh)$ be the crowding that their bids produce. Then the equilibrium crowding lies between the two,
\begin{equation}\label{eq:between}
  \min\{\kh,\ k_j\} \;\le\; k^*_j \;\le\; \max\{\kh,\ k_j\} .
\end{equation}
Neither of the two is therefore further from $k^*_j$ than they are from each other, and that distance, $|\kh - k_j|$, is at most $\mu$.
\end{corollary}

\noindent\emph{Proof.} The crowding $C_j$ never rises with $k$, and $k^*_j$ is the largest member of the set $S$ (steps 1 and 4 of the proof of Proposition~\ref{prop:equilibrium}). If the joiners expect too little, $\kh < k^*_j$, then $k_j = C_j(\kh) \ge C_j(k^*_j) \ge k^*_j$. If they expect too much, $\kh > k^*_j$, take any $k'$ with $k^*_j < k' \le \kh$. It is not in $S$, so $k_j = C_j(\kh) \le C_j(k') < k'$, and since $k'$ can be as close to $k^*_j$ as we like, $k_j \le k^*_j$. If $\kh = k^*_j$, then $k_j \ge k^*_j$ as well. In each case $k^*_j$ lies between $\kh$ and $k_j$, which is \eqref{eq:between}. Both $\kh$ and $k_j$ lie between 1 and $1+\mu$, so they are at most $\mu$ apart. \qed

A guess that is too high therefore ends in a block that is not crowded enough, because too few joiners buy. This is what Table~\ref{tab:equilibrium} shows for the base economy, where the rule of thumb is too high for most firms and the run has fewer buyers and fewer blocks that sell out than the equilibrium. The simulation finds $k^*_j$ by halving the interval between 1 and the crowding that the bids produce when every joiner expects 1, fifty times.

The cost of a wrong choice in Table~\ref{tab:equilibrium} is the size of \eqref{eq:gain} at $k^*_j$, the gain that a joiner who was too cautious gave up or the loss that one who was too eager made. In the base economy a common guess of 1.06 would cost 86 percent less than the rule of thumb of 1.16, and only a separate guess for each firm costs nothing.

\section{Additional Results}\label{app:results}

This appendix has the tables behind Section~\ref{sec:robustness} and two variants of Table~\ref{tab:score}.

Table~\ref{tab:tests} gives the design on twenty draws of the base economy, then with one size changed, and with one rule removed. In panel B one size changes at a time and the fund block takes up the difference. The lock of zero and the tax of 100 percent are two of the four rules of Section~\ref{sec:rules}, and panel C has the other two. The column for the floor benchmark is \eqref{eq:benchout}. A larger insiders' block is also a block that sells. At a deal of 1.0 a sixth of the shares on offer is left to the fund, and at 3.5 almost all of them are sold. The cash block cuts both ways. A larger one means more tax, and it leaves fewer usable points, which makes the same insiders' block a better deal, so outsiders end with 0.734 instead of 0.807. In return 99.2 percent of the shares on offer are sold instead of 93.9.

\begin{table}[!htbp]
\centering
\caption{The design on twenty draws of the base economy, with one size changed, and with one rule removed.}\label{tab:tests}
\small
\begin{tabularx}{\linewidth}{@{}>{\raggedright\arraybackslash}Xrrrrrrr@{}}
\toprule
 & & All & Insiders' & \multicolumn{2}{c}{Outsiders, $\rout$} & Blocks & Insiders \\
\cmidrule(lr){5-6}
 & Deal, & citizens, & premium, & in the & at the floor & sold & pay \\
 & $\delta$ & $\bar r$ & $R$ & runs & benchmark & (percent) & (percent) \\
\midrule
\multicolumn{8}{@{}l}{\emph{A. The base settings on twenty draws}} \\
Mean & 2.50 & 0.925 & 2.04 & 0.766 & 0.750 & 98.0 & 43.1 \\
Lowest draw & 2.49 & 0.925 & 2.02 & 0.764 & 0.749 & 96.5 & 42.0 \\
Highest draw & 2.53 & 0.925 & 2.06 & 0.768 & 0.751 & 99.1 & 43.7 \\
\addlinespace[3pt]
\multicolumn{8}{@{}l}{\emph{B. One size changed}} \\
Insiders' block $w$ of 10 percent & 1.00 & 0.925 & 1.01 & 0.923 & 0.925 & 83.5 & 98.3 \\
\quad 15 percent & 1.50 & 0.925 & 1.31 & 0.872 & 0.867 & 90.0 & 66.1 \\
\quad 20 percent & 2.00 & 0.925 & 1.64 & 0.820 & 0.808 & 94.9 & 51.8 \\
\quad 30 percent & 3.00 & 0.925 & 2.49 & 0.713 & 0.692 & 99.2 & 37.0 \\
\quad 35 percent & 3.50 & 0.925 & 3.02 & 0.659 & 0.633 & 99.7 & 32.3 \\
Cash block $a$ of 20 percent & 2.08 & 0.950 & 1.89 & 0.807 & 0.797 & 93.9 & 47.3 \\
\quad 40 percent & 3.13 & 0.900 & 2.13 & 0.734 & 0.704 & 99.2 & 40.3 \\
Lock $\phi$ of zero (no lock) & 1.79 & 0.925 & 1.79 & 0.799 & 0.787 & 92.9 & 55.4 \\
\quad 40 percent & 4.17 & 0.925 & 2.21 & 0.744 & 0.717 & 99.9 & 32.3 \\
Tax $\tx$ of zero & 2.50 & 1.000 & 1.90 & 0.848 & 0.825 & 97.8 & 45.3 \\
\quad 100 percent (no payout) & 2.50 & 0.700 & 2.20 & 0.565 & 0.525 & 79.9 & 40.0 \\
\addlinespace[3pt]
\multicolumn{8}{@{}l}{\emph{C. One rule removed}} \\
No floor & 2.50 & 0.925 & 2.06 & 0.763 & 0.750 & 100.0 & 42.6 \\
No exchange & 2.50 & 0.925 & 1.86 & 0.790 & 0.750 & 79.9 & 40.0 \\
\bottomrule
\end{tabularx}
\end{table}

Table~\ref{tab:others} changes the three assumptions about insiders and the value of cash (Section~\ref{sec:sim-economy}), and then the economy. Each row gives the lowest and the highest outcome over the values tried. Turnout matters most, and outsiders do worst where the blocks just sell out at their floor. That is at a turnout of 70 percent, close to the threshold of 69, where they end with 0.763. The value of cash decides how many joiners buy, 94 percent of them when cash is worth its face value and 2 percent when it is worth five times that. The row on the expected crowding replaces the rule of thumb first by the expectation of no crowding at all and then by the equilibrium crowding of each firm, and outsiders end with 0.766, 0.768 and 0.767.

\begin{table}[!htbp]
\centering
\caption{The design under other behavior and in other economies, with the lowest and the highest outcome over the values tried.}\label{tab:others}
\small
\begin{tabularx}{\linewidth}{@{}>{\raggedright\arraybackslash}X>{\raggedright\arraybackslash}p{1.30in}rrrrrr@{}}
\toprule
 & & \multicolumn{2}{c}{Outsiders, $\rout$} & \multicolumn{2}{c}{Premium, $R$} & \multicolumn{2}{c}{Blocks sold (\%)} \\
\cmidrule(lr){3-4}\cmidrule(lr){5-6}\cmidrule(l){7-8}
What is changed & Values tried & lowest & highest & lowest & highest & lowest & highest \\
\midrule
\multicolumn{8}{@{}l}{\emph{Behavior}} \\
Turnout, $\eta$ & 0.6 to 1 & 0.763 & 0.786 & 1.88 & 2.06 & 82.2 & 100.0 \\
Value of cash, $\cv$ & 1 to 5 & 0.765 & 0.786 & 1.88 & 2.04 & 81.0 & 99.9 \\
Both together & $\eta$ 0.6 to 1, $\cv$ 1 to 3 & 0.755 & 0.806 & 1.74 & 2.13 & 68.4 & 100.0 \\
Insiders' valuations, $\sigma_\theta$ & 0.1 to 0.5 & 0.764 & 0.770 & 2.01 & 2.06 & 96.8 & 98.5 \\
Expected crowding & $\kh$, 1, $k^*_j$ & 0.766 & 0.768 & 2.02 & 2.04 & 98.0 & 99.1 \\
\addlinespace[3pt]
\multicolumn{8}{@{}l}{\emph{The economy}} \\
Points, $\sigma_B$ & 0 to 0.78 & 0.766 & 0.766 & 2.04 & 2.04 & 98.0 & 98.0 \\
Firm sizes, $\sigma_L$ & 0.5 to 1.2 & 0.766 & 0.766 & 2.03 & 2.04 & 97.9 & 98.0 \\
Book values, $\sigma_K$ & 0.3 to 0.7 & 0.764 & 0.766 & 2.04 & 2.05 & 93.9 & 98.0 \\
Investors per firm, $\bar n$ & 1 to 8 & 0.766 & 0.767 & 2.03 & 2.04 & 97.5 & 99.1 \\
Investors' values, $\sigma_v$ & 0.3 to 0.7 & 0.766 & 0.767 & 2.03 & 2.04 & 96.9 & 98.7 \\
Firms, $J$ & 5 to 40 & 0.766 & 0.767 & 2.03 & 2.04 & 97.5 & 98.1 \\
Citizens, $N$ & 20,000 to 100,000 & 0.766 & 0.766 & 2.04 & 2.04 & 96.9 & 98.0 \\
\bottomrule
\end{tabularx}
\end{table}

Table~\ref{tab:counts} repeats the comparison of Table~\ref{tab:score} in two other ways. Panel A counts a unit of cash as $\cv = 1.5$ and not as one. Under the design outsiders hold a third of their wealth in cash and insiders 6 percent, so the gap between them narrows, and the order of the systems stays the same. Panel B gives every citizen the same number of points, as the Russian system did.

\begin{table}[!htbp]
\centering
\caption{The design and the Russian system with cash counted at its value to citizens, and with equal points.}\label{tab:counts}
\small
\begin{tabularx}{0.92\linewidth}{@{}>{\raggedright\arraybackslash}Xrrr@{}}
\toprule
 & & \multicolumn{2}{c}{The Russian system} \\
\cmidrule(l){3-4}
 & The design & as designed & as it turned out \\
\midrule
\multicolumn{4}{@{}l}{\emph{A. The base economy, with cash counted at $\cv$}} \\
Outsiders' value per point & 0.894 & 0.362 & 0.362 \\
Insiders' premium & 1.81 & 7.07 & 8.32 \\
Gini index of wealth less that of points & 0.043 & 0.290 & 0.320 \\
Wealth of the richest 1 percent (percent) & 4.7 & 9.6 & 10.1 \\
\addlinespace[3pt]
\multicolumn{4}{@{}l}{\emph{B. The base economy, with the same number of points for every citizen}} \\
Outsiders' value per point & 0.766 & 0.325 & 0.325 \\
\quad lowest and highest outsider & 0.766, 0.766 & 0.217, 0.699 & 0.217, 0.699 \\
Insiders' premium & 2.04 & 7.85 & 9.25 \\
Gini index of wealth & 0.152 & 0.525 & 0.558 \\
\bottomrule
\end{tabularx}
\end{table}

\clearpage

\section{The Russian System as Rebuilt}\label{app:russia}

This appendix gives the rules of the rebuilt system in the order in which they run, says which of them come from the record and which we had to assume, and changes the assumptions one at a time. The system runs on the base economy of Section~\ref{sec:base}, with the same citizens, points, firms and book values.

\subsection*{The rules as simulated}
\begin{enumerate}[leftmargin=2.2em,itemsep=1pt,topsep=3pt]
  \item \emph{Face value.} A point has a face value, the book value of all firms divided by all points. In the base economy this is 61 percent of the value of a point at cash prices.
  \item \emph{The split.} Every firm is cut into 51 percent for its insiders, 29 percent for the voucher auction and 20 percent that the state keeps.
  \item \emph{The insiders' purchase.} The insiders of a firm buy their block at 1.7 times its book value. They hand in their points at face value toward this price, and each of them receives a part of the block in proportion to the points held. In the base economy insiders hand in all their points, which covers 23 percent of the price. The rest is due in cash, and we count it as nothing.
  \item \emph{What outsiders do.} An outsider does one of three things with all the points held: sells them for cash, places them with a voucher fund, or bids them in the voucher auction of one firm. Who does what is drawn at random, with chances such that a quarter of all points is sold and a quarter is placed with funds. The remaining points of the outsiders, 30 percent of all points in the base economy, are bid directly. The firm of a bidder is drawn with chances in proportion to the number of insiders of each firm.
  \item \emph{Funds and buyers.} The funds bid the points placed with them, and whoever bought the points that were sold bids those. Both spread their points over the firms in proportion to the number of insiders.
  \item \emph{The voucher auction.} The auction block of a firm is divided among all points bid for it by rule \eqref{eq:voucher}.
  \item \emph{A fund point and the price of a point.} A point placed with a fund is worth the shares that the funds win, valued at cash prices and divided by the points placed with them. A point sells for this value divided by $\cv$. At that price a citizen who values cash at $\cv$ is as well off selling the point as placing it with a fund.
  \item \emph{The two versions.} As designed, the points sold are bought by outside investors, who keep the shares that these points win. As it turned out, they are bought with company money, and the shares that they win in a firm go to the insiders of that firm in proportion to their points. The money is not deducted from the value of the firm.
\end{enumerate}
What everyone ends with is valued as Section~\ref{sec:yardstick} sets out, with cash at face value, shares at cash prices and a point placed with a fund at the value of rule 7.

\begin{table}[!htb]
\centering
\caption{The rebuilt Russian system on the base economy with one assumption changed.}\label{tab:variants}
\small
\begin{tabularx}{0.92\linewidth}{@{}>{\raggedright\arraybackslash}Xrrr@{}}
\toprule
 & All citizens, & Outsiders, & Insiders' \\
 & $\bar r$ & $\rout$ & premium, $R$ \\
\midrule
As designed & 0.770 & 0.325 & 7.89 \\
As it turned out & 0.860 & 0.325 & 9.28 \\
\addlinespace[3pt]
\multicolumn{4}{@{}l}{\emph{As designed, with one change}} \\
Nobody sells points & 0.800 & 0.362 & 7.07 \\
Every outsider places the points with a fund & 0.800 & 0.362 & 7.07 \\
40 percent of all points are sold, not 25 & 0.752 & 0.302 & 8.48 \\
40 percent of all points are placed with funds, not 25 & 0.770 & 0.325 & 7.89 \\
Half of the points sold are bought with company money & 0.815 & 0.325 & 8.58 \\
Funds and buyers spread their points by book value & 0.770 & 0.324 & 7.89 \\
Funds and buyers spread their points by cash price & 0.770 & 0.324 & 7.90 \\
A bidder's firm is drawn in proportion to book value & 0.770 & 0.325 & 7.88 \\
The insiders' block is handed over free & 0.776 & 0.260 & 10.97 \\
\bottomrule
\end{tabularx}
\end{table}

\subsection*{The record and our assumptions}

The following comes from the record of Section~\ref{sec:background}. Insiders buy 51 percent of the firm at 1.7 times its book value and may pay in vouchers \cite{bsv1993}. A voucher can be sold, placed with a fund or bid, and the auction divides the shares by rule \eqref{eq:voucher} \cite{bsv1994}. Managers bought vouchers with money of their firms \cite{bkt2000}. Two sizes are set close to the record, 29 percent of a firm for the voucher auction, where the record has up to 30 percent, and the remaining 20 percent for the state \cite{bsv1993}.

The rest is assumed. A quarter of all points is sold and a quarter is placed with funds. An outsider bids in one firm, and funds and buyers spread their points over all firms. The price of a point follows from the value of a point placed with a fund. And the cash part of the insiders' price counts as nothing.

The last assumption carries the most weight. In the base economy the formula price of the insiders' blocks is 104 percent of their value at cash prices, and the part of it that is due in cash is 80 percent of that value. Had insiders paid 92 percent of the cash part in real money, the premium of the system as designed would have been that of our design. We follow the record, by which the price was very low next to the market value of the assets (Section~\ref{sec:failures}).

\subsection*{The assumptions changed one at a time}

Table~\ref{tab:variants} runs the system again on the base economy with one assumption changed each time. The outsiders' value per point stays between 0.26 and 0.36, and the premium between 7.1 and 11.0. Outsiders gain most when nobody sells, because a point sold brings less than a point placed with a fund is worth. They lose most when the insiders' block is handed over free. Insiders then keep their points and bid them in the auction of their own firm, where they take shares that would have gone to outsiders.

\section{Simulation and Code}\label{app:code}

The simulator, the notebooks and every saved run are in a public repository, \url{https://github.com/Arom-MFE/mass-privatization-auctions}. The numbers of this paper are those of commit \texttt{ee90d27}.
\begin{itemize}[leftmargin=1.5em,itemsep=1pt,topsep=3pt]
  \item The notebook \texttt{main.ipynb} runs the base economy of Section~\ref{sec:base} step by step, draws its charts and saves the run in \texttt{runs/run\_01}.\\ {\small\url{https://github.com/Arom-MFE/mass-privatization-auctions/blob/main/main.ipynb}}
  \item The notebook \texttt{scenarios.ipynb} runs the cases of Section~\ref{sec:robustness}, each on twenty draws, and saves them in \texttt{runs/run\_01\_scenarios}.\\ {\small\url{https://github.com/Arom-MFE/mass-privatization-auctions/blob/main/scenarios.ipynb}}
  \item The folder \texttt{russia\_program} holds the rebuilt Russian system of Appendix~\ref{app:russia}. It is run as a script on the saved base economy and writes \texttt{runs/run\_01\_russia}.
  \item The folder \texttt{sim} holds the simulator, one module for each step of the sale, and the folder \texttt{scenarios} the code behind the second notebook.
\end{itemize}

A run is fixed by the settings of Table~\ref{tab:settings} and by the number of its draw, from which every random number is made, so every number in the tables and figures of the paper can be recomputed exactly. The base economy is draw 42, and the twenty draws of Section~\ref{sec:robustness} are draws 1 to 20. A run goes through the steps of the paper in their order: the economy, round 1, the payout and the usable points, round 2, the settlement, and then wealth and every measure. The economy, round 1 and round 2 draw from three separate streams of random numbers, so a change in a setting of one step leaves the draws of the other steps as they were. The two draws of round 2, whether an insider joins and how the insider values the firm, are made for every insider, so a change in the turnout changes who joins and leaves every valuation as it was. A firm's size $L_j$ is its share $\exp(\sigma_L z_j) / \sum_k \exp(\sigma_L z_k)$ of the $\iota N$ insiders, rounded to whole persons and raised to 100 where it falls below, and the largest firm takes up the difference so that the sizes add up to $\iota N$.

Three scripts compute a saved run again from its own files and compare it step by step, with 53 checks for the base economy, 40 for the rebuilt Russian system and 9 for the cases of Section~\ref{sec:robustness}. The code is plain Python with NumPy, pandas and Matplotlib, and the file \texttt{README.md} says how to install and run it. The code and the paper differ in a few words. The code says workers for insiders, first price for cash price, planned crowding for the crowding that joiners expect, seed for a draw and scenario for a case.

\end{document}